\documentclass[journal=jctcce,manuscript=article,email=true]{achemso}
\usepackage{placeins}
\usepackage[T1]{fontenc}
\usepackage{amsmath,amssymb,bm}
\usepackage{graphicx}
\usepackage{booktabs}
\usepackage{array}
\newcolumntype{R}{>{$}r<{$}}
\usepackage[version=4]{mhchem}
\usepackage{siunitx}
\usepackage{xcolor}

\DeclareSIUnit\hartree{\ensuremath{E_\text{h}}}
\DeclareSIUnit\bohr{\ensuremath{a_0}}
\usepackage{upgreek}
\DeclareSIPrefix{\micro}{\text{\textmu}}{-6}

\usepackage[most]{tcolorbox}
\newtcolorbox{placeholderbox}[1]{enhanced, breakable, colback=black!3, colframe=black!25, boxrule=0.4pt,
  arc=1.5pt, left=6pt, right=6pt, top=4pt, bottom=4pt, fontupper=\small\sffamily\color{black!70},
  coltitle=black!75, colbacktitle=black!8, fonttitle=\small\sffamily\bfseries, title={#1}}

\newcommand{\pendingvalue}{{\sffamily\color{black!55}[pending]}}

\makeatletter
\newcommand{\pendinglabel}[1]{\begingroup\def\@currentlabel{\pendingvalue}%
  \edef\@tmp{\detokenize{#1}}\expandafter\pendinglabel@\@tmp-\@nil\endgroup}
\def\pendinglabel@#1-#2-\@nil{\label{#1:#2}}
\makeatother

\newcommand{\B}{\mathbf B}
\newcommand{\pib}{\bm\pi}

\newcommand{\rperp}{\mathbf r_\perp}

\title{Molecules in Neutron-Star Magnetic Fields from a Magnetic Green's Function in
       Multiresolution Analysis}
\author{Armen Harutyunyan}
\affiliation{Department of Condensed Matter Physics, Yerevan State University, A. Manoogian 1, 0025 Yerevan, Armenia}
\author{Florian A. Bischoff}
\affiliation{Institut f\"ur Chemie, Humboldt-Universit\"at zu Berlin, Unter den Linden 6, D-10099 Berlin, Germany}
\email{florian.bischoff@hu-berlin.de}

\begin{document}

\begin{abstract}
The electronic structure of molecules in a magnetic field of more than $B=10^{12}\,\text{G} = 425\,B_0$ is computed using a new Green's function approach in multiresolution analysis (MRA) in the Hartree--Fock formalism, extending the treatable field strengths by several orders of magnitude.
No specific structure or orientation, e.g. along the magnetic field, of the molecule is required. 
The results are shown to have \si{\micro\hartree} accuracy.
We determine the potential energy surface of triplet $\mathrm{H}_2$ at $1$, $10$, and $100\,B_0$ and the equilibrium geometries of quartet $\mathrm{H}_3$ from $1$ to $1000\,B_0$.
The Green's function ansatz inverts the magnetic kinetic energy $\pi^2/2m$ with $\pi = p + eA$ to solve the integral Hartree--Fock equation. 
Different kernels for the Green's function are derived and discussed: the bound-state Helmholtz kernel inverts on only the canonical kinetic energy operator $p^2/2m$, the Mehler kernel includes the diamagnetic, harmonic potential, and two magnetic kernel variants also include the Zeeman term.
All kernels give gauge-origin invariant energies up to the precision threshold of MRA.
\end{abstract}

\section{Introduction}
\label{sec:intro}

Neutron stars carry the strongest magnetic fields known in nature: $10^{12}$--$10^{13}$\,G for ordinary radio pulsars and up to $10^{15}$\,G for magnetars.\cite{Lai2001,Harding2006,Kaspi2017}
With the atomic unit of field $B_0=2.35\times10^{9}$\,G.\cite{Lai2001} These correspond to $B \approx (4\times10^2$--$4\times10^5)B_0$.
Atoms  become much more tightly bound; the ionization energy of hydrogen rises from 13.6\,eV at zero field to 76\,eV at $10^{11}$\,G and
161\,eV at $10^{12}$\,G.\cite{Lai2001}
Also, atoms  become needle-shaped: In a field along $z$, the motion of an electron in the $xy$ plane is quantized into Landau levels, and the field
confines the electron in this plane to a radius of about the magnetic length $\ell_B=(\hbar/eB)^{1/2}$.
In atomic units $\ell_B=B^{-1/2}$\,bohr, about 0.05\,bohr at $10^{12}$\,G, twenty times smaller than the Bohr radius. 
Along the field the electron is held only by the Coulomb attraction of the nuclei. 

The deformation of the atom changes chemical bonding. 
At fields of about $B_0$, a new type of chemical bonding occurs, perpendicular paramagnetic bonding: the antibonding
orbital of a diatomic molecule is stabilized in the perpendicular orientation, so that the molecule can form a
bond.\cite{Lange2012}
In even stronger fields two needle-shaped atoms overlap most when they sit end to end, with the bond
axis parallel to $\B$. In strong fields the ground states of \ce{H2} and of linear hydrogen chains therefore
have their axis along the field.\cite{Lai2001,Lai1992}

Such atoms and molecules can be present in the outermost layer of a neutron star, together with
free electrons and nuclei or a condensed surface, and this layer emits the thermal X-rays of
the star. The proportions of these species depend on their binding energies, the temperature
and the density. Bound species can contribute absorption features to the
spectrum.\cite{Lai1997,Potekhin2014} Interpreting observed spectra therefore requires atomic and
molecular energies at neutron-star field strengths, for excited states as well as ground states. For a
molecule, the excited states include oscillations of the molecular axis about the field
direction. For \ce{H2+} the zero-point energy of this oscillation can exceed that of the
vibration along the field,\cite{Larsen1982} and for \ce{H2} its excitation energies can exceed
those of the vibration along the field.\cite{Lai1996}

At neutron-star field strengths, most calculations exploit the axial symmetry of an atom, or of a molecule whose
axis is parallel to the field. 
Hartree-Fock calculations in the Landau regime, in which the transverse motion of each
electron is restricted to a single Landau orbital, were done for the atoms H to Ar and Fe and for molecular
chains,\cite{Neuhauser1987} for excited states and transition rates of H, He, C, N and Si,\cite{Miller1991}
and for \ce{H2} and hydrogen chains.\cite{Lai1992} 
The Landau regime is valid when the spacing of the Landau levels, $\hbar\omega_c=B$ in atomic units, greatly exceeds the Coulomb binding of the innermost
electrons, about $Z^2$\,\si{\hartree}, that is, for $B\gg Z^2B_0$. 
At $B\sim B_0$ the Coulomb attraction mixes the Landau levels and the approximation fails.\cite{Lai2001} 

Other Hartree-Fock calculations used a flexible basis set or numerical grids: energies were obtained for He, Li and
C with optimized Slater-type basis sets up to $8$, $5.4$ and $21.6\,B_0$, respectively,\cite{Jones1996} with a two-dimensional mesh method for carbon up to
$10^4\,B_0$,\cite{Ivanov1999} with two-dimensional finite elements for hydrogen and helium up to
$20\,B_0$,\cite{Thirumalai2009} and with fully numerical methods, with the molecular axis parallel to the field, for
\ce{H2}\cite{Kravchenko1997,Lehtola2019} and, up to $10\,B_0$, for \ce{HeH+}, \ce{LiH}, \ce{BeH+}, \ce{BH}
and \ce{CH+}.\cite{Lehtola2019} Density-functional calculations, with the electrons in the lowest Landau level,
gave energies of H, He, C and Fe atoms and of their linear molecules (\ce{H_N} up to $N=10$, \ce{He_N}
up to 8, \ce{C_N} up to 5, \ce{Fe_N} up to 3) from 425 to $8.5\times10^5\,B_0$.\cite{Medin2006} Accurate reference results are available for the hydrogen atom, from an exact
power-series solution up to $4000\,B_0$,\cite{Kravchenko1996} for one-electron
molecular ions such as \ce{H2+} and \ce{H3^{2+}}, from variational calculations up to
$1.9\times10^4\,B_0$,\cite{Turbiner2006} and for helium, from configuration-interaction calculations up to
$100\,B_0$\cite{Becken1999} and from 100 to $10^4\,B_0$.\cite{Al-Hujaj2003} The electronic structure of \ce{H2} parallel to the field is known in
detail,\cite{Kravchenko1997,Detmer1997,Detmer1998,Schmelcher2001,Nader2021} including the changes of the ground
state at $0.18\,B_0$ from the bound $^1\Sigma_g$ state to the essentially
unbound $^3\Sigma_u$ state, and at $12.3\,B_0$ to the tightly bound $^3\Pi_u$ state. Variational calculations show that the linear chain \ce{H3}, with its axis parallel to the
field, is stable above $81\,B_0$.\cite{Nader2019}

However, molecules don't need to be linear, and the linear ones don't need to be aligned with the magnetic field.
Calculations for molecules at a general angle to the field are much fewer: the Lagrange-mesh calculations of
\ce{H2+} by Baye \textit{et al.} at 1, 10 and $100\,B_0$,\cite{Baye2009} the multiconfigurational Hartree-Fock
treatment of tilted \ce{H2} in the adiabatic approximation by Lai and Salpeter above $425\,B_0$,\cite{Lai1996}
and the Hartree-Fock calculations of Kubo with optimized anisotropic Gaussian basis sets up to
$1000\,B_0$.\cite{Kubo2007} Kubo found at the Hartree-Fock level that the most stable orientation of triplet \ce{H2} is
perpendicular to the field at $1\,B_0$, at $37^\circ$ to the field at $10\,B_0$ and parallel at $100\,B_0$.
At 1 and $10\,B_0$ the parallel geometry is therefore not the equilibrium orientation.

Molecules of arbitrary structure and orientation can be treated with London atomic orbitals, at
the Hartree-Fock,\cite{Tellgren2008} coupled-cluster\cite{Stopkowicz2015} and full configuration-interaction
level,\cite{Austad2020} with efficient integral algorithms\cite{Irons2017} and point-group
symmetry,\cite{Kitsaras2026}  but only for relatively small fields at $\sim B_0$.
With these methods, Lange \textit{et al.} showed at the full
configuration-interaction level that the lowest triplet state of \ce{H2}, which is dissociative without a field,
becomes bound with the molecular axis perpendicular to the field at fields of about $B_0$, as Hartree-Fock
calculations had suggested,\cite{Kubo2007} and explained it by a new mechanism, perpendicular paramagnetic
bonding.\cite{Lange2012} The basis sets of these
methods, however, are uncontracted versions of field-free Gaussian basis sets. As the field deforms the
orbitals from spherical to needle-like shapes, such basis sets converge poorly, and the basis-set error grows
rapidly with the field. For diatomic molecules parallel to the field, the basis-set truncation error of an uncontracted aug-cc-pVTZ-based basis set increases from approximately 1 kcal/mol at zero field to values exceeding 1000 kcal/mol ($1.6\,E_h$) at $10\,B_0$.\cite{Lehtola2019} For molecules in general orientation,
uncontracted aug-cc-pVQZ basis sets are generally reliable up to $2\,B_0$, and beyond $B_0$ their errors depend
strongly on the electronic state and orientation; for the triplet helium dimer at $5\,B_0$ they
overestimate the Hartree-Fock well depth by 72\,m\si{\hartree}, almost 40\,\%.\cite{Farhaz2025}

At magnetic field strengths typical of neutron stars, the basis set
must accurately describe orbitals that are strongly compressed
perpendicular to the field and elongated along it. Multiresolution analysis (MRA) provides such an adaptive representation. Space is divided into boxes, within which molecular orbitals are represented by polynomial expansions. The boxes are recursively subdivided wherever additional spatial resolution is required to achieve a user-defined numerical precision. Thus, the representation adapts to the spatial variation of the orbitals without requiring a predefined atom-centered basis set.\cite{Harrison2004,alpert,Beylkin2008,Harrison2016} For orbitals with negative energies, the Schrödinger equation is
reformulated as an integral equation using the bound-state
Helmholtz (BSH) Green's function.\cite{Harrison2004,Kalos1962} The nuclear attraction potential $-Z/r$ is singular at the nucleus,
giving rise to orbital cusps that require very fine spatial resolution. A similarity transformation regularizes the nuclear potential and removes these cusps from the orbitals to be represented numerically.\cite{Bischoff2014a,Bischoff2014b} Nuclear
gradients, the forces on the nuclei needed to optimize molecular structures, are also
available.\cite{Yanai2004,Bischoff2020} In earlier work, one of the authors extended MRA Hartree-Fock calculations to magnetic fields and computed the structure of \ce{H3} at field strengths up to $5\,B_0$ with microhartree numerical accuracy and for arbitrary molecular orientations relative to the field.\cite{Bischoff2020} In that approach, the magnetic contributions to the kinetic energy, the orbital Zeeman term $\tfrac{B}{2}L_z$ and the diamagnetic term $\tfrac{B^2}{8}r_\perp^2$, are treated as part of the effective potential. The diamagnetic term is a two-dimensional harmonic potential that grows quadratically and without bound with the distance $r_\perp$ from the gauge origin, measured perpendicular to the field. Since such an unbounded potential can hinder or prevent convergence of the MRA solver, it was held constant
beyond a radius at which the orbitals had already decayed below the numerical threshold, leaving them unaffected within the prescribed numerical accuracy. At neutron-star fields these terms are two orders of magnitude larger and amplify the numerical noise of the orbitals in every iteration.
This problem is avoided if the magnetic terms are not treated as a potential at all, but are included in the
operator that is inverted, i.e., if the complete magnetic kinetic operator is inverted. The heat kernel $e^{-t\hat T_B}$ of
this operator is known in closed form,\cite{Sondheimer1951} and its Green's function follows from it as a
one-dimensional integral over $t$. The kernel contains, however, a phase factor that couples the
two coordinates perpendicular to the field. The kernel is therefore not a convolution and cannot be applied with
the separated operators of MRA.

In this work, we investigate different approaches to solving the
orbital equation within MRA by varying how much of the magnetic
kinetic energy operator is inverted. The BSH kernel of the earlier work inverts only the field-free kinetic
energy. The Mehler kernel also inverts the diamagnetic term, so that only the Zeeman term remains in the
potential. Two further kernels invert the complete magnetic kinetic operator and remove the coupling of the
transverse coordinates exactly. In the first, a Fourier transform along one transverse direction turns the
magnetic Green's function into a sum over modes, each of which is a product of Gaussian convolutions and
Gaussian masks. In the second, the propagator is factorized into a chain of one-dimensional Gaussian
convolutions separated by phase multiplications, in the symmetric or in the Landau gauge. In both magnetic
kernels every factor is bounded, the Landau-level structure is contained in the kernel, and neither kernel assumes
a particular orientation of the molecule.

\section{Theory}
\label{sec:theory}

\subsection{Molecules in a uniform magnetic field}
\label{sec:hamiltonian}
We consider a nonrelativistic electron of mass $m_e$ and charge $q=-e$ in a uniform field $\B=B\hat{\mathbf z}$,
$\B=\nabla\times\mathbf A$. Minimal coupling gives the kinetic momentum $\pib=\mathbf p-q\mathbf A=\mathbf p+e\mathbf A$,
with $\mathbf p=-i\hbar\nabla$, and the orbital kinetic-energy operator $\hat T_B=\pib^2/2m_e$.
Different $\mathbf A$ can give the same $\B$, e.g. the symmetric gauge or the Landau gauges in $x$ or $y$, for all of which $\nabla\cdot\mathbf A=0$ holds
\begin{align}
  \mathbf A(\mathbf r)&=\tfrac12\B\times\mathbf r=\tfrac B2(-y,x,0), && \qquad\text{symmetric}\label{eq:gauge}\\
\mathbf A(\mathbf r)&= \begin{cases}  B(-y,0,0), \\  B(0,x,0)\end{cases}&& \qquad\text{Landau}
\end{align}
with the gauge origin at the origin of the simulation cell.
In the symmetric gauge $\mathbf A\cdot\mathbf p=\tfrac B2L_z$ with
$L_z=xp_y-yp_x$, $\mathbf A^2=\tfrac{B^2}{4}r_\perp^2$ with $r_\perp^2=x^2+y^2$, and in atomic units
($\hbar=m_e=e=1$) yields
\begin{equation}
  \hat T_B=\tfrac12\pib^2=-\tfrac12\nabla^2+\tfrac{B}{2}L_z+\tfrac{B^2}{8}r_\perp^2 .
  \label{eq:TB}
\end{equation}
The three terms are the field-free kinetic energy, the linear orbital (Zeeman) coupling and the quadratic diamagnetic
term.

The nonrelativistic molecular Hamiltonian with the magnetic field axis along the $z$ coordinate contains the kinetic energy, the spin-Zeeman term for the electrons, and the Coulomb interaction between the charged particles (electrons and nuclei).
\begin{align}
\hat H	&=\sum_i\hat T_{B,i} + \sum_iB_z S_{z,i} + \sum_{i<j} \frac{1}{|\mathbf r_i - \mathbf r_j|} - \sum_{iA} \frac{Z_A}{|\mathbf R_A - \mathbf r_i|} + \sum_{A<B}\frac{Z_AZ_B}{|\mathbf R_A -\mathbf R_B|}
\end{align}

The solution of the molecular system in the Hartree-Fock approximation is the antisymmetrized product of orbitals $\psi_i(\mathbf r)$ which can be represented as a linear combination of Gaussian basis functions, or in an adaptive wavelet basis as in this paper.

\subsection{Multiresolution analysis}
For self-consistency we briefly recapitulate the essence of multiresolution analysis (MRA) here, details can be found e.g. in Refs.~\citenum{alpert,Harrison2004,Bischoff2019}.
An $n$-dimensional function $f(\mathbf r)$ can be represented as
\begin{align}
f(\mathbf r)	&\approx f^n(\mathbf r) = \sum_{\mathbf k \mathbf l} s^n_{\mathbf k\mathbf l}\phi^n_{\mathbf k \mathbf l}(\mathbf r)
\end{align}
with $\phi$ the scaling function, a polynomial of order $k$ defined in a subinterval $[2^{-n}\mathbf l,2^{-n}(\mathbf l+1)]$, where the $n$-dimensional offset is indicated by $\mathbf l$.
The scale $n$ gives the $n$-th refinement of the initial simulation cell.
With increasing refinement $n$ or with increasing polynomial order $k$ the representation approaches completeness.

The MRA structure can be represented as an adaptive octo-tree (in 3 dimensions), where further refinement of a given interval is usually based on the $L_2$ error.
A number of operations can be realized in MRA: addition, pointwise multiplication, inner products, norms, differentiation, convolution.
This enables the solution of a number of numerical problems, in particular of differential equations such as the Schrödinger equation.

\subsection{Solving the molecular Schr\"odinger equation}
\label{sec:integral}
Each orbital satisfies a one-particle equation with the Hartree--Fock potential $V_\mathrm{HF}$, which contains the
nuclear, Coulomb and exchange potentials,
\begin{align}
  \big[\hat T_B+V_\mathrm{HF}\big]\psi &=E\psi  \label{eq:orbital}\\
  V_\text{HF}	&=J -K + V_\text{nuc}
\end{align}
The equation is solved by inversion
\begin{align}
\psi    &=-\left(T_\text{eff}-E\right)^{-1} V_\text{eff} \;\psi = -G_\text{eff} V_\text{eff} \psi
\label{eq:fixedpoint}
\end{align}
where $T_\text{eff}$ and $V_\text{eff}$ can be defined in different ways (here in the symmetric gauge):
\begin{align}
\left(-\frac{1}{2}\nabla^2 - E\right) \psi  &= -\left(\frac{B}{2}L_z + \frac{B^2}{8}\mathbf r_\perp^2 + V_\text{HF}\right)\psi \label{eq:BSH} \\
\left(-\frac{1}{2}\nabla^2  + \frac{B^2}{8}\mathbf r_\perp^2 - E\right) \psi  &= -\left(\frac{B}{2}L_z + V_\text{HF}\right)\psi \label{eq:Mehler} \\
\left(-\frac{1}{2}\nabla^2  +\frac{B}{2}L_z + \frac{B^2}{8}\mathbf r_\perp^2- E\right) \psi  &=  - V_\text{HF}\psi \label{eq:magnetic}
\end{align}
$T_\text{eff}-E$ is the operator on the left and $V_\text{eff}$ the operator on the right-hand side, so
$V_\text{eff}=V_\text{HF}$ only for the magnetic kernel. 
We invert the canonical kinetic operator only through the bound-state Helmholtz (BSH) kernel via Eq.~\eqref{eq:BSH}, or the harmonic oscillator through the Mehler kernel via Eq.~\eqref{eq:Mehler}, or the complete magnetic kinetic operator through the magnetic kernel of Eq.~\eqref{eq:magnetic}.
The BSH form is that of the earlier work\cite{Bischoff2020} and is given for reference only; its one-dimensional
heat kernel is the building block of the other kernels. In this work we use the Mehler kernel and three
realizations of the magnetic kernel: the Fourier kernel and two chained versions in the symmetric and Landau gauges.

\subsubsection{General Green's function approach}
The general form of the Green's function and its position representation $G(r,r',E)$ is
\begin{align}
G(E)    &=\left(T-E\right)^{-1} =\int_0^\infty \mathrm dt \;e^{Et} e^{-tT} \\
G(\mathbf r,\mathbf r',E)   &=\int_0^\infty \mathrm dt \; e^{Et} K(\mathbf r,\mathbf r',t),
\end{align}
with $K(\mathbf r,\mathbf r',t)$ the heat kernel.

If the kernel has the form $K(r,r',t) = K(r-r',t)$ the Green's functions can be expressed as a sum over Gaussian convolutions,  and the analytical form of the position representation of the Green's function is not needed:
In this case, the time parameter $t$ is used directly or via a suitable substitution, e.g. $t = e^{-2u}$, to discretize the integral into a sum of Gaussians.\cite{Beylkin2005a}

The respective Green's functions are presented below.

\subsubsection{Bound-state Helmholtz (BSH) kernel}
The bound-state Helmholtz Green's function is 3D isotropic and has the form of a convolution
\begin{align}
G^\text{BSH}_E   &=\left(-\frac{1}{2}\nabla^2 - E\right) ^{-1}\\
K^\text{BSH}(\mathbf r,\mathbf r',t)   &=(2\pi t)^{-3/2} e^{-\frac{1}{2t}(\mathbf r-\mathbf r')^2}\\
G_E^\text{BSH}(\mathbf r,\mathbf r') = G_E^\text{BSH}(\mathbf r-\mathbf r') &= \frac{e^{-\sqrt{-2E} |\mathbf r-\mathbf r'|}}{2 \pi |\mathbf r-\mathbf r'|}
\end{align}
The discretized kernel is given by
\begin{align}
G(\mathbf r,\mathbf r',E)   &=\int_0^\infty \mathrm dt (2\pi t)^{-3/2} e^{Et - \frac{1}{2t}(\mathbf r-\mathbf r')^2}\\
            &\approx\sum_k^M c_k e^{-\alpha_k (\mathbf r-\mathbf r')^2}
\end{align}
In 1D the BSH kernel reads as
\begin{align}
K^{1D-\text{BSH}}(x,x',t)  &=\left(2\pi t\right)^{-1/2} e^{-\frac{(x-x')^2}{2 t}}
\end{align}

\subsubsection{Mehler kernel for the harmonic potential}
The Mehler kernel is the integral kernel for inverting the harmonic oscillator. 
In the plane perpendicular to the magnetic axis the diamagnetic potential assumes the form of a 2D harmonic oscillator, while along the $z$-axis the particle can move freely.
The 1D Mehler kernel for a harmonic oscillator reads as
\begin{align}
G^{1D-\text{Mehler}}_E &=\left(-\frac{1}{2}\nabla^2 +\frac{1}{2}\omega^2 x^2 - E\right) ^{-1}   \\
K_{\mathrm{HO}}(x,x';t) &= \sqrt{\frac{\omega}{2\pi\sinh\omega t}}\;
\exp\Bigl[-\frac{\omega}{2}\coth(\omega t)\,(x^{2}+x'^{2}) + \frac{\omega}{\sinh(\omega t)}\,xx'\Bigr]\label{eq:Mehler1}
\end{align}
For vanishing potential $\omega\rightarrow 0$ the 1D-Mehler kernel transforms into the 1D-BSH kernel.
As written in Eq.~\eqref{eq:Mehler1} the Mehler kernel cannot be used in MRA, as the variables are not separated. 
However, it can be rewritten as a convolution accompanied by two multiplications as
\begin{align}
K_{\mathrm{HO}}(x,x';t) = g_t(x)\,\mathcal N_t(x-x')\,g_t(x'),
\end{align}
with
\begin{align}
g_t(x) &= e^{-m_t x^{2}}, & m_t &= \tfrac{\omega}{2}\tanh(\omega t/2),\\
\mathcal N_t(x-x') &= \sqrt{c_t/\pi}\;e^{-c_t(x-x')^{2}}, & c_t &= \tfrac{\omega}{2}\big/\sinh(\omega t).
\end{align}
where, after discretization of the kernel, $M$ Gaussian convolutions $\mathcal N_t(x-x')$ are each bracketed by two local multiplications.
For comparison: the BSH kernel also has $M$ Gaussian convolutions that act on the same function and can therefore be evaluated on the same MRA tree.

\subsubsection{Mehler kernel for the magnetic field}\label{ssec:mehler}
The magnetic Mehler kernel consists of a free-space $z$-direction and a 2D harmonic oscillator, with $V=\frac{B^2}{8}\left(x^2 + y^2\right) = \frac{1}{2}\omega^2\left(x^2 + y^2\right)$. 
The derivative and the potential operators for different directions commute, so the kernels separate in each direction
\begin{align}
G^{\text{magnetic-Mehler}}_E &=\left(-\frac{1}{2}\left(\nabla_x^2 +\nabla_y^2 +\nabla_z^2\right) +\frac{1}{2}\omega^2 \left(x^2 + y^2\right) - E\right) ^{-1}   \nonumber \\
        &=\int_0^\infty \mathrm dt\, e^{Et} e^{-t\left(-\frac12\nabla_x^2+\frac12\omega^2 x^2\right)} e^{-t\left(-\frac12\nabla_y^2 + \frac12\omega^2 y^2\right)} e^{\frac{t}{2}\nabla_z^2}\\
K^\text{magnetic-Mehler}(r,r';t) &= K^\text{1D-Mehler}(x,x';t) K^\text{1D-Mehler}(y,y';t)K^\text{1D-BSH}(z,z';t)\nonumber\\
        &=\frac{c_t}{\pi}\left(2\pi t\right)^{-1/2} g_t(\mathbf r_\perp) e^{-c_t(\mathbf r_\perp'-\mathbf r_\perp)^2 - \frac{1}{2t}(z-z')^2} g_t(\mathbf r_\perp')
\end{align}
where the variable $t$ is shared between the kernels and $\omega=\frac B2$.

\subsubsection{Magnetic kernel -- Fourier-transform version}
For $\mathbf B$ along $z$ the vector potential has no $z$ component, in the symmetric as in the Landau gauges, so the kinetic operator splits into
commuting parts, $\hat T_B=\hat T_\perp+\tfrac12p_z^2$ with $\hat T_\perp=\tfrac12\pib_\perp^2$, and the heat kernel factorizes accordingly,
$K_B=K_z\,K_\perp$, into the free one-dimensional kernel along the field and the transverse magnetic
kernel:\cite{Sondheimer1951}
\begin{gather}
  K_z(z,z';t)= K^{1D-\text{BSH}}(z,z';t)=\frac{1}{\sqrt{2\pi t}}\exp\!\Big[-\frac{(z-z')^2}{2t}\Big],
  \label{eq:Uz}\\
  K_\perp(\rperp,\rperp';t)=\frac{B}{4\pi\sinh(Bt/2)}
  \exp\!\Big[-\frac B4\coth\!\Big(\frac{Bt}2\Big)|\rperp-\rperp'|^2+i\frac{B}{2}(xy'-yx')\Big].
  \label{eq:Uperp}
\end{gather}
$K_z$ does not depend on $B$. $K_\perp$ tends to $\delta(\rperp-\rperp')$ for $t\to0^+$ and to the free
two-dimensional heat kernel for $B\to0$; it carries the magnetic phase and the Landau-level structure.

The first part of $K_\perp$ is a Gaussian of $\rperp-\rperp'$, but the phase $\tfrac B2(xy'-yx')$ couples each output
coordinate to an input coordinate of the other transverse axis. 
$K_\perp$ is therefore not a simple convolution and it cannot be treated similarly to the Mehler kernel, where input and output coordinates do not couple.
For one proper time $t$ we write eq~\eqref{eq:Uperp} as
\begin{equation}
  K_\perp=C_t\,e^{-\Omega_t(x-x')^2-\Omega_t(y-y')^2+i\frac B2(xy'-yx')}
\end{equation}
with
\begin{equation}
  C_t=\frac{B}{4\pi\sinh(Bt/2)},\quad \Omega_t=\frac B4\coth\frac{Bt}2
\end{equation}

The identity $xy'-yx'=(xy-x'y')-(x+x')(y-y')$ separates the phase into a factor of the
output point, a factor of the input point and a remainder that depends on $y$ and $y'$ only through $\eta=y-y'$ 
\begin{equation}
  K_\perp(x,x',\eta,t)=e^{iBxy/2}\;C_t\,e^{-\Omega_t(x-x')^2-\Omega_t\eta^2-i\frac{B}{2}(x+x')\eta}\;e^{-iBx'y'/2},
  \label{eq:step1}
\end{equation}
Using the identity
\begin{align}
 K_\perp(x,x',\eta,t)    &=\frac1{2\pi}\int \mathrm dq\; e^{iq\eta} \int\mathrm d\eta'\; e^{-iq\eta'} K_\perp(x,x',\eta',t)
\end{align}
the square in the exponent of the second integral can be completed:
\begin{equation}
  \int_{-\infty}^{\infty}\mathrm d\eta'\;e^{-iq\eta'}\,e^{-\Omega_t\eta'^2-i\frac{B}{2}(x+x')\eta'}=\sqrt{\frac\pi\Omega_t}\;e^{-(q+\frac{B}{2}(x+x'))^2/4\Omega_t},
\end{equation}
leaving
\begin{equation}
  C\,e^{-\Omega(x-x')^2-\Omega\eta^2-i\frac{B}{2}(x+x')\eta}=\frac1{2\pi}\int dq\;e^{iq\eta}\;
  C\sqrt{\frac\pi\Omega}\;e^{-\Omega(x-x')^2-(q+\frac{B}{2}(x+x'))^2/4\Omega}.
  \label{eq:step2}
\end{equation}
The dependence on $y$ and $y'$ in $e^{iq\eta} = e^{{iq(y-y')}}$ can be separated to a product of an output factor $e^{iqy}$ and an input factor $e^{-iqy'}$.

Finally the integration over $x'$ can be turned into a convolution.
With $X_q=-q/B$, $u=x-X_q$ and $u'=x'-X_q$ one has $q+\tfrac B2(x+x')=\tfrac B2(u+u')$
and $x-x'=u-u'$. Using $(u+u')^2=2u^2+2u'^2-(u-u')^2$ and $a=B^2/16\Omega$,
\begin{equation}
  -\Omega(u-u')^2-a(u+u')^2=-2a\,u^2-(\Omega-a)(u-u')^2-2a\,u'^2 .
\end{equation}
One has $a=\tfrac B4\tanh\tfrac{Bt}2$, hence $\alpha_t=2a=\tfrac B2\tanh\tfrac{Bt}2$ and, by $\coth x-\tanh x=2/\sinh2x$,
$c_t=\Omega-a=B/(2\sinh Bt)$. The prefactor is $C\sqrt{\pi/\Omega}=\sqrt{B/(2\pi\sinh Bt)}=\sqrt{c_t/\pi}$,
the normalization of $\mathcal N_t$. Together,
\begin{equation}
  C\sqrt{\frac\pi\Omega}\;e^{-\Omega(x-x')^2-(q+\frac{B}{2}(x+x'))^2/4\Omega}=g_t(x-X_q)\,\mathcal N_t(x-x')\,g_t(x'-X_q),
  \label{eq:step3}
\end{equation}
which is the one-dimensional Mehler kernel of eq~\eqref{eq:Mehler1} with the cyclotron frequency $\omega=B$, centred
at the guiding centre $X_q$: $\alpha_t$ and $c_t$ are $m_t$ and $c_t$ of the Mehler kernel at $\omega=B$. In the
magnetic Mehler kernel of Section~\ref{ssec:mehler}, by contrast, $\omega=B/2$.
The result is the exact identity
\begin{equation}
  K_\perp(x,y;x',y')=e^{iBxy/2}\;\frac1{2\pi}\int_{-\infty}^{\infty}\!dq\;e^{iq(y-y')}\,
  g_t(x-X_q)\,\mathcal N_t(x-x')\,g_t(x'-X_q)\;e^{-iBx'y'/2},
  \label{eq:separation}
\end{equation}
with $X_q=-q/B$ and
\begin{equation}
  g_t(u)=e^{-\alpha_t u^2},\qquad \mathcal N_t(s)=\sqrt{\frac{c_t}{\pi}}\,e^{-c_t s^2},\qquad
  \alpha_t=\frac B2\tanh\frac{Bt}2,\qquad c_t=\frac{B}{2\sinh Bt}.
  \label{eq:mc}
\end{equation}
With eq~\eqref{eq:separation}, one application of the Green's function on a function $f=V_\text{eff} \psi_\nu$ reads as
\begin{equation}
  \begin{aligned}
  F_\nu(x',q,z')&=\int dy'\;e^{-iqy'}\,e^{-iBx'y'/2}\,\big[V_\mathrm{eff}\psi_\nu\big](x',y',z'),\\
  \Psi_{\nu+1}(x,q,z)&=-t_\mathrm{min}F_\nu(x,q,z)-\sum_{k=0}^{M}w_k\,e^{t_kE}\;g_{t_k}(x-X_q)\\
     &\qquad\times\int dx'\,dz'\;\mathcal N_{t_k}(x-x')\,K_z(z,z';t_k)\,g_{t_k}(x'-X_q)\,F_\nu(x',q,z'),\\
  \psi_{\nu+1}(x,y,z)&=e^{iBxy/2}\;\frac1{2\pi}\int dq\;e^{iqy}\;\Psi_{\nu+1}(x,q,z).
  \end{aligned}
  \label{eq:working}
\end{equation}
The first and last lines are a phase multiplication with a Fourier
transform in $y$ and its inverse, done once per application; only the middle line runs over the proper-time nodes, and
for every mode $q$ it is a separable two-dimensional Gaussian convolution in $(x,z)$ between two masks in $x$.
The phase multiplication $e^{-iBx'y'/2}$ is the gauge transformation to the Landau gauge $\mathbf A=(0,Bx,0)$, in
which the kernel is translation invariant in $y$; this Landau gauge differs from the one of the chain kernel
below, $\mathbf A=(-By,0,0)$.

For large $B$ the phase will be oscillating with a very high frequency, requiring deep refinements in the MRA tree and/or high polynomial orders.
Furthermore, the nuclear cusp in the wave function and the singularity of the molecular potential will require a high cutoff in the integration over $q$.
The cusp and the singularity can be removed from the working equations through the nemo approach, cf. Sec~\ref{ssec:nemo}.

\subsubsection{Symmetric and Landau chains}\label{sssec:meth_chains}
An alternative implementation of the magnetic Green's function goes along the following lines.
In the symmetric gauge we have
\begin{align}
\pi_x   &=p_x - \frac{B}{2}y\\
\pi_y   &=p_y + \frac{B}{2}x\\
T_\perp&=\frac{1}{2}\left(\pi_x^2 + \pi_y^2\right)   = \frac{1}{2}\left(p_x^2 + p_y^2\right) + \frac{B}{2}L_z + \frac{B^2}{8}\left(x^2 + y^2\right)
\end{align}
The operators $\pi_x$ and $\pi_y$ do not commute, so the exponential $e^{-t\frac12 \left(\pi_x^2 + \pi_y^2\right)}$ cannot be factorized trivially, but the following identity holds
\begin{align}
e^{-t\frac12 \left(\pi_x^2 + \pi_y^2\right)}  &= e^{-a_t \pi_y^2}\; e^{-s_t\pi_x^2}\; e^{-a_t \pi_y^2},
\qquad a_t=\frac{\tanh(Bt/2)}{2B},\quad s_t=\frac{\sinh(Bt)}{2B}\label{eq:symmetric_factorized}
\end{align}
which turns the single application of the full Green's function into a chain of applications of 1D Green's functions.
By virtue of the identity
\begin{align}
e^{-i\lambda xy} p_y e^{i\lambda xy} = p_y + \lambda x
\end{align}
a gauge transformation can remove the harmonic potential from a given direction. 
Thus
\begin{align}
\pi_x &= e^{+iBxy/2}\, p_x\, e^{-iBxy/2} &\rightarrow e^{-s_t\pi_x^2} &= e^{+iBxy/2} e^{-s_t p_x^2} e^{-iBxy/2}\\
\pi_y &= e^{-iBxy/2}\, p_y\, e^{+iBxy/2} &\rightarrow e^{-a_t\pi_y^2} &= e^{-iBxy/2} e^{-a_t p_y^2}  e^{+iBxy/2}
\end{align}
A suitable sequence of these transformations will enable us to apply a BSH-type convolution for each of the three terms of the expression above, yielding
\begin{align}
e^{-t\hat T_\perp} f
= e^{-iBxy/2}\, G_y(2a_t)\Bigl[ e^{+iBxy}\, G_x(2s_t)\Bigl[ e^{-iBxy}\, G_y(2a_t)\bigl[ e^{+iBxy/2} f \bigr]\Bigr]\Bigr]\label{eq:symmetric_chain}
\end{align}
with the normalized Gaussian convolutions of variance $2a$
\begin{align}
G_y(2a)[f] = e^{-a p_y^2}f &=\frac{1}{\sqrt{4\pi a}}\int \mathrm dy'\;e^{-(y-y')^2/4a}f(y')
\end{align}
For each term of the quadrature node $t$ there are 3 convolutions and 4 phase multiplications.
The convolution over the $z$ direction can be combined with the $x$ convolution, cf Sec.~\ref{sec:implementation}.

If the calculation is run in the Landau gauge in the first place instead of in the symmetric gauge, the first and last phase transformations in Eq.~\eqref{eq:symmetric_chain} can be omitted.

\subsection{Regularization of the wave function and the potential}\label{ssec:nemo}
The molecular potential has a singularity at the nuclei, giving rise to a cusp in the wave function.
These features require a more finely resolved MRA structure, a higher cutoff for the Fourier transformation, and a lower interval start for the proper time integration $t_\text{min}$, all of which lead to high computational costs and lower accuracy.
We therefore regularize potential and wave function through the nemo approach\cite{Bischoff2014a}.
The nemo approach corresponds to a similarity transform of the potential using the factor $R$, a product of atomic Slater functions $S(r)$, which encapsulates the orbitals' cusps.
\begin{align}
  R(r)  &=\prod_A S_A(r)\\
  \phi_i(r)  &=R(r)F_i(r)\\
  U_\text{reg}  &= V + R^{-1}[T_B,R]
\end{align}
with $T_B=\frac{1}{2} \pi^2$.
The nemos $F$ are smooth, and the regularized potential $U_\text{reg}$ that appear in the working equations of the SCF procedure don't have a singularity any more.
The Green's function is unchanged under the nemo similarity transform.
The nemo approach is exact.

\subsection{Energy update without derivatives}
\label{app:energy}
The kinetic energy expectation value requires the derivative of the orbital, which might carry a strongly oscillating magnetic phase.
To avoid the direct evaluation of the kinetic energy, we may write 
\begin{align}
\psi_{\nu+1}=-G_B(E)V_\mathrm{eff}\psi_\nu\qquad\Leftrightarrow\qquad (\hat T_\text{eff}-E)\psi_{\nu+1}=-V_\mathrm{eff}\psi_\nu
\end{align}
Then
\begin{equation}
  \langle\psi_{\nu+1}|\hat T_\text{eff}|\psi_{\nu+1}\rangle=E\langle\psi_{\nu+1}|\psi_{\nu+1}\rangle
  -\langle\psi_{\nu+1}|V_\mathrm{eff}|\psi_\nu\rangle .
\end{equation}
The left-hand side is real, so the last term may be replaced by its real part, and the Rayleigh quotient of
$\psi_{\nu+1}$ is
\begin{equation}
  \frac{\langle\psi_{\nu+1}|\hat T_\text{eff}+V_\mathrm{eff}|\psi_{\nu+1}\rangle}{\langle\psi_{\nu+1}|\psi_{\nu+1}\rangle}
  =E+\frac{\operatorname{Re}\langle\psi_{\nu+1}|V_\mathrm{eff}|\psi_{\nu+1}-\psi_\nu\rangle}{\langle\psi_{\nu+1}|\psi_{\nu+1}\rangle}.
  \label{eq:eupdate}
\end{equation}
It contains only the potential and overlaps, as in the kinetic-energy-free update of Jensen
\latin{et~al.}\cite{Jensen2017,Jensen2023} At the fixed point $\psi_{\nu+1}=\psi_\nu$
and the update vanishes.
This scheme works for any splitting of $T$ and $V$, and is closely related to the second-order update of Ref.~\citenum{Harrison2004}.

\section{Implementation}
\label{sec:implementation}

\subsection{Chain kernels}
\label{sec:chain-impl}
The symmetric chain applies the factorization of Section~\ref{sssec:meth_chains},
\begin{equation}
  e^{-t\hat T_B}f=e^{-iBxy/2}\,G_y(2a_t)\Bigl[e^{+iBxy}\,G_{xz}(2s_t,t)\Bigl[e^{-iBxy}\,
  G_y(2a_t)\bigl[e^{+iBxy/2}f\bigr]\Bigr]\Bigr],
  \label{eq:chain-impl}
\end{equation}
with the free $z$ motion merged into the $x$ convolution: $G_{xz}(2s,t)$ is the product of normalized
Gaussians of variance $2s$ in $x$ and $t$ in $z$, a single two-dimensional apply. The Landau chain is the
same operator without the two outer phases; it acts on orbitals in the gauge $\mathbf A_L=(-By,0,0)$,
$\psi_L=e^{+iBxy/2}\psi$, which removes the plane-wave factor that the symmetric gauge gives to orbitals
centred off the field axis in $x$ direction. 

\paragraph{Propagation.} The quadrature nodes are evaluated in increasing order, each from the previous one,
\begin{equation}
  \begin{aligned}
  G_B(E)f&\approx t_\mathrm{min}f+e^{-iBxy/2}\sum_nw_ne^{(E-B/2)t_n}S_n,\\
  S_n&=e^{B\Delta_n/2}e^{-\Delta_n\hat T}S_{n-1},\qquad S_0=e^{+iBxy/2}f,
  \end{aligned}
\end{equation}
with $\Delta_n=t_n-t_{n-1}$ and $\hat T$ the operator inside the outer phases of Eq.~\eqref{eq:chain-impl}
(Landau chain: $S_0=f$, no outer phase). The factor $e^{Bt/2}$ removes the zero-point energy $B/2$ of the
lowest Landau level, so that $S_n$ stays of order one under the absolute truncation threshold. Each step is split
into sub-steps with $|B|\delta t\le2$: for larger steps the wide $x$ convolution (variance $\sinh(B\delta t)/B$) and
the $y$ convolutions nearly cancel, which is unstable under truncation. Beyond $t_\mathrm{LLL}$(see Supporting Information) only the free $z$ motion is propagated.

\paragraph{Phase multiplications.} Each sub-step contains two multiplications by $e^{\mp iBxy}$, and the
outer phases two more per application. Before each multiplication, the tree is refined where the best
polynomial of degree $k-1$ misses the phase by more than $\eta\,\epsilon$ relative to the norm of the box
($\eta=0.1$, refined recursively); the product is then formed at the quadrature points and truncated. The
narrow short-time kernels acting on these phase-multiplied functions dominate the cost.

\subsection{Orbital guess}

The initial orbitals are the eigenvectors of the one-electron Hamiltonian
$\hat h=\hat T_B+V_\mathrm{nuc}$ in a small field-adapted basis. The basis contains the functions of a standard
atomic basis set and, for $B\neq0$, on every nucleus $A$ the Slater functions
\begin{equation}
  \chi_{A,m,\kappa}(\mathbf r)=\bigl[(x-X_A)-i\,\mathrm{sgn}(B)\,(y-Y_A)\bigr]^m\,e^{-\kappa|\mathbf r-\mathbf R_A|},
  \qquad m=0,1,\quad\kappa=\sqrt2\,Z_A\times\{1,2,4\},
\end{equation}
where $m=1$ is the $p$ function with $L_z=-\mathrm{sgn}(B)$ preferred by the field. The larger exponents
account for the compression of the atom along the field.
Every basis function $\chi$ centred at $\mathbf R_A$ is squeezed across the field and magnetically translated,
\begin{equation}
  \chi(\mathbf r)\to e^{-i\frac B2(X_Ay-Y_Ax)}\,e^{-\frac{|B|}8|\mathbf r_\perp-\mathbf R_{A\perp}|^2}\,\chi(\mathbf r),
\end{equation}
and, for the Landau chain, multiplied by $e^{iBxy/2}$.

\subsection{Energy evaluation}
Two energies are evaluated. The variational energy
$E_\mathrm{var}=\sum_i\bigl[\tfrac12\|\pib\psi_i\|^2+\langle\psi_i|V_\mathrm{nuc}|\psi_i\rangle\bigr]
+\sum_{i<j}(J_{ij}-K_{ij})+E_\mathrm{nn}-NB/2$, evaluated with the derivative operator of Alpert \textit{et al.},\cite{alpert}
needs derivatives of orbitals that carry strong phases and start to scatter at strong fields.
The kernel-consistent energy
\begin{equation}
  E_\mathrm{k}=\sum_iE_i-\sum_{i<j}(J_{ij}-K_{ij})+E_\mathrm{nn}-NB/2
  \label{eq:ekernel}
\end{equation}
with the kernel energies $E_i$ of eq~\eqref{eq:eupdate}, which do not contain the spin-Zeeman term,
needs no derivatives and equals $E_\mathrm{var}$ at self-consistency.
The kernel-consistent energy is numerically more stable due to the absence of derivatives.
It converges linearly with the precision threshold $\epsilon$.

With a fixed gauge origin and no atom-centered basis functions, only $V_\mathrm{nuc}$ and $E_\mathrm{nn}$ depend on the
nuclear positions, and the Hellmann--Feynman gradient
$\mathbf g_A=\langle\rho|\partial V_\mathrm{nuc}/\partial\mathbf R_A\rangle+\partial E_\mathrm{nn}/\partial\mathbf R_A$
is numerically exact for the converged UHF state. 

\subsection{Smoothed nuclear potential}
\label{sec:smoothing}
Following Harrison,\cite{Harrison2004} the nuclear potential is smoothed to $V_c=-\tfrac{Z}{c}u(r/c)$, with the smoothing radius $c$ and
$u(x)=\operatorname{erf}(x)/x+e^{-x^2}/\sqrt{\pi}$.
Based on a perturbative analysis the leading order error is
\begin{align}
  \Delta E &\approx 8\pi 0.1 Z^2\rho(0)c^3
\end{align}
The density at the nucleus is given by $\rho(0)=Z^3g(\beta)/\pi$, where the field dependence enters through $g(\beta) = g(B/Z^2)$. 
A fit to the variational H atom yields
\begin{align}
g(\beta)    &=(1+0.2128\beta)\left(1+0.874 \ln (1+0.3394\beta)\right)
\end{align}
The smoothing radius is then
\begin{equation}
  c(Z,\epsilon_\text{prec},B)=\left[\frac{\min(10^{-3},\epsilon_\text{prec}/2)}{0.65\,Z^5\,g(|B|/Z^2)}\right]^{1/3},\label{eq:smoothing_radius}
\end{equation}
with $\epsilon_\text{prec}$ the smoothing precision, which is independent of the accuracy threshold $\epsilon$. 
The expression reduces to the MADNESS rule at $B=0$.

If the potential is regularized in the nemo approach the smoothing does not apply.

\section{Computational Details}
\label{sec:modeling}

The method is implemented in MADNESS\cite{Harrison2016} (program \texttt{znemo}).\cite{MADNESSmagnetic} 
The polynomial order is $k=10$, the precision thresholds $\epsilon$ are given in the text.
A Slater-type nemo factor with exponent 2.0 is used in all nemo calculations, in the other calculations $\epsilon_\text{prec}=10^{-6}$ was used.
The simulation box size is $[-20,20]$ bohr. All kernel parameters (the quadrature step $h$, $t_\mathrm{min}$,
$t_\mathrm{LLL}$, and for the Fourier kernel $r_\mathrm{cut}$, $r_\mathrm{taper}$, $\Delta q$ and
$q_\mathrm{max}$) are derived from $\epsilon$, $B$, the nuclei and the simulation cell as described in the Supporting Information, unless otherwise noted. The SCF iterations are converged to an energy change
below $0.1\epsilon$.

The orbital energies $E_i$, which exclude the spin-Zeeman term, must lie below $B/2$ for the Green's function to exist; an energy closer to $B/2$ than $10^{-3}$\,\si{\hartree}, as in a poor initial guess, is replaced by $B/2-0.05$\,\si{\hartree}.
Iterations are accelerated via KAIN.\cite{Harrison2002}

For the Mehler kernel the Zeeman term is kept on the right hand (potential) side, and the bspline version of its derivatives is used to avoid amplifying noise.\cite{bspline}
The kinetic energy is computed as $\tfrac12\langle\pib^2\rangle$ using the ABGV derivative operator.\cite{alpert}

The spin-Zeeman term is the constant $-NB/2$ and is included in the total energy, so a free electron at rest has $E=0$, and dissociation
energies $D$ are differences of these energies between the separated atoms and the molecule, with clamped nuclei.

\section{Results}
\label{sec:results}

\subsection{Accuracy of the magnetic kernels}
\label{sec:kernels}

Tables~\ref{tab:kern-h}--\ref{tab:kern-he} give the error of the variational energy ($\Delta E_\mathrm{var}$) and of
the kernel-consistent energy ($\Delta E_\mathrm{k}$ of eq~\eqref{eq:ekernel}) of H, of \ce{H2+} and of He $1s\,2p_{-1}$ for the chain, Fourier and Mehler kernels, with bare orbitals (smoothed nuclear potential, Section~\ref{sec:smoothing}) and with nemos
(Section~\ref{ssec:nemo}), at three
precisions $\epsilon$ and $B=1$, 10 and $100\,B_0$.
We do not show the BSH kernel here, because it converges reliably only up to $B\approx 2B_0$, and diverges for all stronger fields.
Bare orbitals are generally less accurate than nemos with all three kernels. 
The chain kernel is affected least: with bare orbitals at $\epsilon=10^{-5}$ its error stays below 30\,\si{\micro\hartree}
(except for \ce{H2+} at $B=100\,B_0$, discussed below). 
With the Fourier and Mehler kernels the error of bare orbitals grows with field and nuclear charge, e.g.\ for He from 66 and 147\,\si{\micro\hartree} at $B=1\,B_0$ to 851\,\si{\micro\hartree} (Fourier) at $B=100\,B_0$, where the Mehler kernel does not converge. 
All results labelled ``chain'' were obtained with the symmetric chain (Section~\ref{sec:chain-impl}). 
Both this kernel and the Fourier kernel act on orbitals in the symmetric gauge, $\mathbf A=\tfrac B2(-y,x,0)$.

\begin{table}[!hbp]
\centering
\caption{Energy error (\si{\micro\hartree}) of H at the gauge origin. Reference: Kravchenko \textit{et al.}\cite{Kravchenko1996}}
\label{tab:kern-h}
\footnotesize
\sisetup{round-mode=places, round-precision=0, group-digits=none}
\setlength{\tabcolsep}{3.0pt}\renewcommand{\arraystretch}{0.92}
\begin{tabular}{l l S[table-format=3.0] S[table-format=3.0] S[table-format=4.0] S[table-format=-3.0] S[table-format=4.0] S[table-format=4.0] @{\hspace{14pt}} S[table-format=-2.0] S[table-format=-2.0] S[table-format=3.0] S[table-format=-3.0] S[table-format=4.0] S[table-format=-4.0]}
\toprule
 & & \multicolumn{6}{c}{$\Delta E_\mathrm{var}$} & \multicolumn{6}{c}{$\Delta E_\mathrm{k}$} \\
\cmidrule(lr){3-8}\cmidrule(lr){9-14}
 & & \multicolumn{2}{c}{chain} & \multicolumn{2}{c}{Fourier} & \multicolumn{2}{c}{Mehler} & \multicolumn{2}{c}{chain} & \multicolumn{2}{c}{Fourier} & \multicolumn{2}{c}{Mehler} \\
\cmidrule(lr){3-4}\cmidrule(lr){5-6}\cmidrule(lr){7-8}\cmidrule(lr){9-10}\cmidrule(lr){11-12}\cmidrule(lr){13-14}
$B/B_0$ & $\epsilon$ & {bare} & {nemo} & {bare} & {nemo} & {bare} & {nemo} & {bare} & {nemo} & {bare} & {nemo} & {bare} & {nemo} \\
\midrule
1 & $10^{-4}$ & 19.1 & -0.4 & 48.1 & -1.3 & 148 & 0.6 & 3.0 & 0.0 & 53.1 & -3.7 & 344 & -43.6 \\
 & $3\times10^{-5}$ & 18.3 & 0.0 & 20.0 & -0.1 & 52.48 & 0.2 & -0.8 & 1.2 & 20.8 & -1.9 & 165 & -16.7 \\
 & $10^{-5}$ & 2.5 & 0.1 & 8.46 & 0.1 & 18.9 & 0.1 & -0.1 & 0.0 & 9.7 & -1.3 & 71.4 & -10.8 \\
\midrule
10 & $10^{-4}$ & 105 & 7.6 & 132 & 2.6 & 333 & 33.4 & -5.0 & 0.9 & 147 & -58.4 & 1092 & -406 \\
 & $3\times10^{-5}$ & 17.3 & 2.7 & 60.9 & 0.8 & 143 & 9.1 & -1.4 & -2.4 & 67.7 & -28.8 & 607 & -198 \\
 & $10^{-5}$ & 2.495 & 0.8 & 27.4 & 0.4 & 51.7 & 4.3 & -0.1 & 0.0 & 30.4 & -11.9 & 255 & -93.9 \\
\midrule
100 & $10^{-4}$ & 375 & 331 & 1352 & 220 & 5724 & 3028 & 18.6 & -16.8 & 960 & -278 & 8162 & -1540 \\
 & $3\times10^{-5}$ & 41.7 & 21.49 & 477 & 44.4 & 1340 & 813 & 3.7 & -3.0 & 445 & -217 & 3207 & -1026 \\
 & $10^{-5}$ & 15.2 & 2.9 & 214 & 9.9 & 506 & 172 & 0.1 & -0.3 & 209 & -90.5 & 1866 & -793 \\
\bottomrule
\end{tabular}
\end{table}

\begin{table}[tbp]
\centering
\caption{Energy error (\si{\micro\hartree}) of  \ce{H2+} at $45^\circ$ at the geometry of the reference. Reference: Baye \textit{et al.}\cite{Baye2009}}
\label{tab:kern-h2plus}
\footnotesize
\sisetup{round-mode=places, round-precision=0, group-digits=none}
\setlength{\tabcolsep}{3.0pt}\renewcommand{\arraystretch}{0.92}
\begin{tabular}{l l S[table-format=-3.0] S[table-format=-3.0] S[table-format=-3.0] S[table-format=-3.0] S[table-format=5.0] S[table-format=-6.0] @{\hspace{14pt}} S[table-format=-3.0] S[table-format=-3.0] S[table-format=-3.0] S[table-format=-3.0] S[table-format=6.0] S[table-format=-6.0]}
\toprule
 & & \multicolumn{6}{c}{$\Delta E_\mathrm{var}$} & \multicolumn{6}{c}{$\Delta E_\mathrm{k}$} \\
\cmidrule(lr){3-8}\cmidrule(lr){9-14}
 & & \multicolumn{2}{c}{chain} & \multicolumn{2}{c}{Fourier} & \multicolumn{2}{c}{Mehler} & \multicolumn{2}{c}{chain} & \multicolumn{2}{c}{Fourier} & \multicolumn{2}{c}{Mehler} \\
\cmidrule(lr){3-4}\cmidrule(lr){5-6}\cmidrule(lr){7-8}\cmidrule(lr){9-10}\cmidrule(lr){11-12}\cmidrule(lr){13-14}
$B/B_0$ & $\epsilon$ & {bare} & {nemo} & {bare} & {nemo} & {bare} & {nemo} & {bare} & {nemo} & {bare} & {nemo} & {bare} & {nemo} \\
\midrule
1 & $10^{-4}$ & 7.5 & 48.2 & 58.4 & -22.0 & 188 & -14.4 & 6.1 & -39.8 & 70.6 & -24.8 & 652 & -62.2 \\
 & $3\times10^{-5}$ & 5.2 & 6.3 & 29.3 & 1.0 & 51.6 & 1.8 & 0.8 & -3.3 & 27.5 & 0.3 & 328 & -29.2 \\
 & $10^{-5}$ & 3.9 & 2.1 & 14.7 & 0.8 & 13.8 & 0.3 & -1.0 & -1.8 & 13.9 & 1.3 & 144 & -8.3 \\
\midrule
10 & $10^{-4}$ & 19.4 & -1.7 & 166 & 1.9 & 609 & 165 & 0.7 & -15.0 & 143 & -17.7 & 2803 & 615 \\
 & $3\times10^{-5}$ & 6.6 & -0.2 & 78.0 & -2.1 & 136 & 30.7 & 0.7 & -12.2 & 75.1 & -6.2 & 1236 & 293 \\
 & $10^{-5}$ & 1.4 & 3.9 & 38.46 & -0.5 & 43.2 & 6.7 & 0.5 & -1.2 & 36.6 & 0.3 & 714 & 255 \\
\midrule
100 & $10^{-4}$ & -446 & -418 & 525 & -79.8 & 75274 & 142739 & -562 & -626 & 124 & -822 & 132523 & 190006 \\
 & $3\times10^{-5}$ & -601 & -594 & -181 & -568 & 21117 & 37047 & -634 & -636 & -251 & -750 & 62496 & 87887 \\
 & $10^{-5}$ & -620 & -622 & -437 & -617 & {n.c.} & 8916 & -628 & -627 & -446 & -666 & {n.c.} & 42828 \\
\bottomrule
\end{tabular}
\par\smallskip{\scriptsize n.c.: not converged.}
\end{table}

\begin{table}[tbp]
\centering
\caption{As Table~\ref{tab:kern-h}, for He $1s\,2p_{-1}$. Reference: Ivanov and Schmelcher.\cite{Ivanov2000}}
\label{tab:kern-he}
\footnotesize
\sisetup{round-mode=places, round-precision=0, group-digits=none}
\setlength{\tabcolsep}{3.0pt}\renewcommand{\arraystretch}{0.92}
\begin{tabular}{l l S[table-format=3.0] S[table-format=3.0] S[table-format=4.0] S[table-format=4.0] S[table-format=5.0] S[table-format=5.0] @{\hspace{14pt}} S[table-format=-3.0] S[table-format=-2.0] S[table-format=4.0] S[table-format=-4.0] S[table-format=6.0] S[table-format=-6.0]}
\toprule
 & & \multicolumn{6}{c}{$\Delta E_\mathrm{var}$} & \multicolumn{6}{c}{$\Delta E_\mathrm{k}$} \\
\cmidrule(lr){3-8}\cmidrule(lr){9-14}
 & & \multicolumn{2}{c}{chain} & \multicolumn{2}{c}{Fourier} & \multicolumn{2}{c}{Mehler} & \multicolumn{2}{c}{chain} & \multicolumn{2}{c}{Fourier} & \multicolumn{2}{c}{Mehler} \\
\cmidrule(lr){3-4}\cmidrule(lr){5-6}\cmidrule(lr){7-8}\cmidrule(lr){9-10}\cmidrule(lr){11-12}\cmidrule(lr){13-14}
$B/B_0$ & $\epsilon$ & {bare} & {nemo} & {bare} & {nemo} & {bare} & {nemo} & {bare} & {nemo} & {bare} & {nemo} & {bare} & {nemo} \\
\midrule
1 & $10^{-4}$ & 60.3 & 7.6 & 356 & 8.46 & 873 & 63.49 & -10.0 & 13.1 & 370 & -98.6 & 2916 & -1147 \\
 & $3\times10^{-5}$ & 22.4 & 1.4 & 152 & 1.2 & 351 & 18.0 & -1.6 & -2.2 & 154 & 25.8 & 1509 & -537 \\
 & $10^{-5}$ & 3.1 & 2.6 & 65.6 & 0.8 & 147 & 6.2 & -0.2 & 3.2 & 72.9 & 6.4 & 774 & -273 \\
\midrule
10 & $10^{-4}$ & 169 & 42.6 & 619 & 24.2 & 1677 & 305 & 16.4 & 14.5 & 686 & -231 & 9547 & -1683 \\
 & $3\times10^{-5}$ & 32.9 & 10.49 & 253 & 10.3 & 561 & 56.8 & -0.4 & -1.1 & 286 & -106 & 5206 & 264 \\
 & $10^{-5}$ & 3.3 & 1.8 & 126 & 3.45 & 255 & 14.9 & 0.6 & -7.0 & 135 & -42.3 & 1838 & -311 \\
\midrule
100 & $10^{-4}$ & 693 & 643 & 4701 & 1491 & 29064 & 24059 & -103 & -26.6 & 3618 & -2594 & 117414 & 318555 \\
 & $3\times10^{-5}$ & 96.1 & 78.9 & 1816 & 290 & 7418 & 6102 & -3.2 & -40.1 & 1531 & -863 & 68164 & 53709 \\
 & $10^{-5}$ & 8.2 & 3.46 & 851 & 79.0 & {n.c.} & 1465 & -5.4 & 4.1 & 743 & -422 & {n.c.} & 17593 \\
\bottomrule
\end{tabular}
\par\smallskip{\scriptsize n.c.: not converged.}
\end{table}

\begin{figure}[!tb]
\centering
\includegraphics[width=\linewidth]{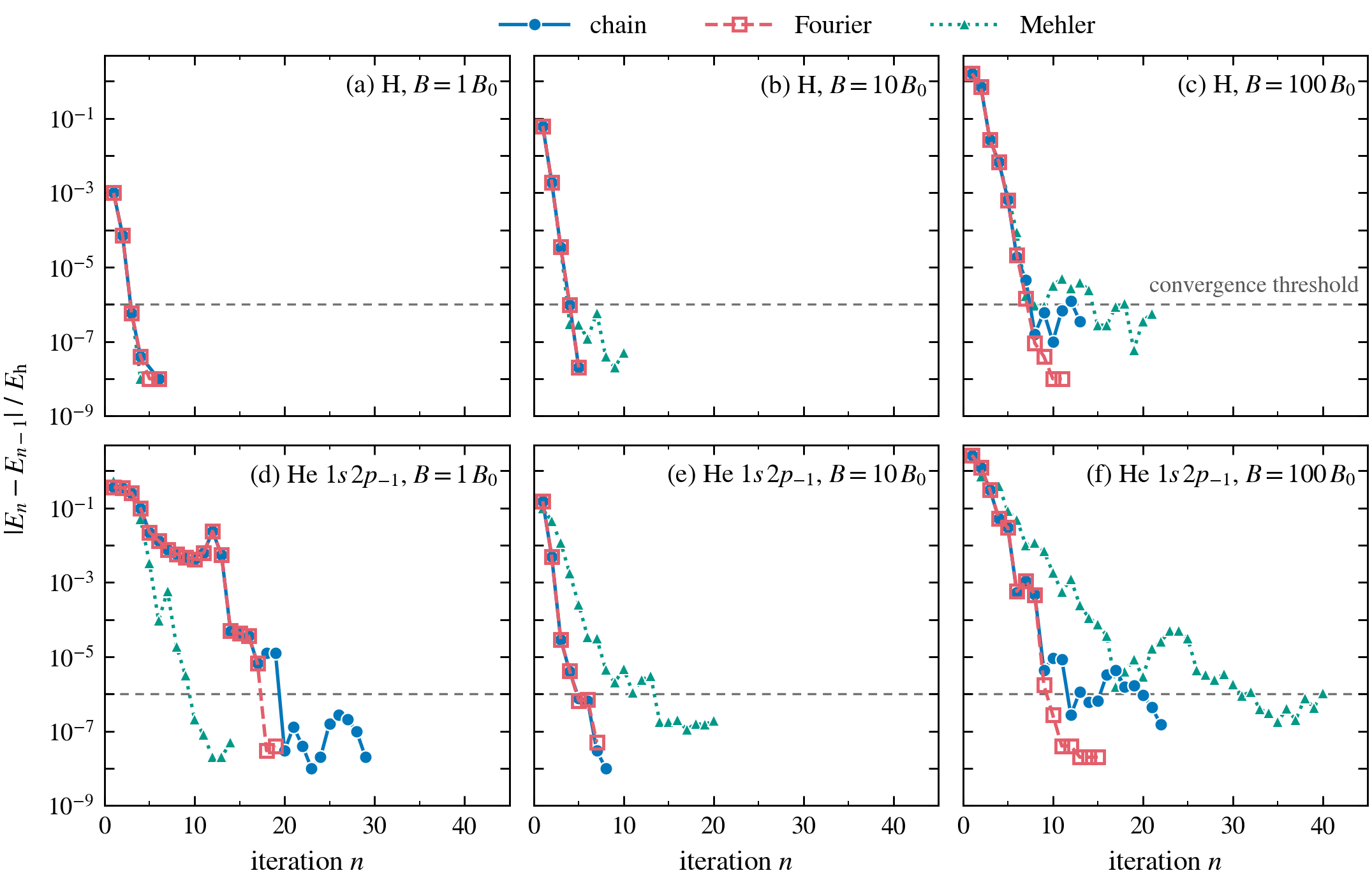}
\caption{Energy change per iteration, $|E_n-E_{n-1}|$, for H and He $1s\,2p_{-1}$ with nemos at $\epsilon=10^{-5}$;
dashed line: energy convergence threshold.}
\label{fig:convergence}
\end{figure}

The Mehler kernel keeps the Zeeman term $\tfrac B2L_z$ in the potential and loses accuracy as the field grows: for the
atoms at the gauge origin its error is 4--15\,\si{\micro\hartree} at $B=10\,B_0$ and 0.17--1.5\,m\si{\hartree} at
$B=100\,B_0$.
The SCF convergence (Figure~\ref{fig:convergence}) shows the same trend: the chain and
Fourier kernels converge alike, while the Mehler kernel needs more iterations as the field grows and at $B=100\,B_0$
fluctuates around the convergence threshold.
However, for smaller fields the Mehler kernel is by far the fastest per iteration, and it could be used for the first few iterations before switching to one of the magnetic kernels.

For \ce{H2+} at $B=100\,B_0$, the chain and Fourier kernels agree within 5\,\si{\micro\hartree}, with deviations of $-622$ and $-617$\,\si{\micro\hartree} from the reference energy, respectively.\cite{Baye2009}
The close agreement between the two formulations suggests that the discrepancy is not specific to either kernel.
\FloatBarrier

\subsection{Displacement from the gauge origin}
\label{sec:translation}

A system moved by $\mathbf R$ perpendicular to the field has the same energy, but its orbitals pick up an additional phase factor from the translation,
\begin{equation}
  \psi_{\mathbf R}(\mathbf r)=e^{-i\mathbf A(\mathbf R)\cdot\mathbf r}\,\psi(\mathbf r-\mathbf R),
  \label{eq:magtrans}
\end{equation}
a plane wave with the wave number $\kappa=\tfrac B2R_\perp$ in the symmetric gauge. In $\pib\psi_{\mathbf R}$ the
contributions of $\mathbf p$ and $\mathbf A$ are each of size $\kappa$ and cancel to the momentum of the centred orbital,
so the representation error of the orbital enters the kinetic energy amplified with $\kappa$.\cite{Bischoff2020}

Table~\ref{tab:trans-h} moves the H atom by various distances $d$ away from the origin, such that the value $\kappa=Bd/2$ is the same for both $B=10B_0$ and $B=100B_0$.
Besides the symmetric chain and the Fourier kernel the table lists the chain in the Landau gauge $\mathbf A=(-By,0,0)$, in which a shift along $x$ carries no phase and a shift by $d$ along $y$ the phase $e^{iBdx}$, with the wave number of the symmetric gauge at $2d$.

The table differentiates in how the energy is computed: either the variational energy $E_\text{var}$ via the kinetic energy $\frac{1}{2}\langle \pi^2\rangle$, or the updating scheme $E_\text{k}$ via the Green's function and the potential energy, thus avoiding the derivative of the highly oscillating orbital.
The translational phase factor affects the precision of the calculation, originating from the $\langle \pi^2\rangle$ contribution.
Translations in a direction that has a component in $A$ pick up the phase and lose precision with increasing $\kappa$.
The strongly oscillating phase increases the expectation value $\langle p^2\rangle$ and $\langle A^2\rangle$, while the $\langle Ap\rangle$ term decreases accordingly.\cite{Bischoff2020}
Translations in the orthogonal direction, still in the plane orthogonal to the field, are not affected (Landau chain, $x$-displacement).
The symmetric chain is also affected, but in a less systematic manner: the errors peak at $\kappa\approx 25$ for $B=100B_0$, but not for $B=10B_0$. We haven't analyzed this in detail, but currently we assume an interplay between the MRA structure and the offset: missing or additional refinement at large enough $\kappa$.
An indication is that the functions become much larger in terms of memory requirements, which is a consequence of the adaptive refinement of MRA.
We also note that the symmetric chain  uses the symmetric Landau gauge, but the Green's function handles $x$ and $y$ directions differently, see Eq.~\eqref{eq:symmetric_factorized}.
The Fourier kernel behaves less systematically, but also picks up numerical errors.

In contrast to the variational energy, the kernel-consistent energy takes no derivative of the orbital and the deviations are nearly constant across all displacements.
The errors decrease with tightened computation thresholds: $\Delta E_\text{var}$  decreases quadratically, while $\Delta E_k$ decreases linearly, with a more accurate starting point.
More details are found in the SI.

\begin{table}[!t]
\centering
\caption{Difference to the reference energy in (\si{\micro\hartree}) of H displaced from the gauge origin by $d$ along $x$ or $y$
(nemos, $\epsilon=10^{-5}$). 
Same $\kappa=Bd/2$ refer to different displacements for different $B$. 
Landau numbers in the gauge $\mathbf A=(-By,0,0)$. Reference: Kravchenko \textit{et al.}\cite{Kravchenko1996}}
\label{tab:trans-h}
\footnotesize
\sisetup{round-mode=places, round-precision=0, group-digits=none}
\setlength{\tabcolsep}{2.8pt}\renewcommand{\arraystretch}{0.95}
\begin{tabular}{l l S[table-format=-3.0] *{3}{S[table-format=-3.0]} S[table-format=-4.0] S[table-format=-3.0] *{5}{S[table-format=-3.0]}}
\toprule
& & \multicolumn{1}{c}{origin} & \multicolumn{5}{c}{along $x$} & \multicolumn{5}{c}{along $y$} \\
\cmidrule(lr){3-3}\cmidrule(lr){4-8}\cmidrule(lr){9-13}
 & $\kappa=Bd/2$ & {0} & {5} & {10} & {20} & {25} & {40} & {5} & {10} & {20} & {25} & {40} \\
\midrule
\midrule
 $B=10\,B_0$ & $d$ (bohr) & & {1} & {2} & {4} & {5} & {8} & {1} & {2} & {4} & {5} & {8} \\
\midrule
 $\Delta E_\text{var}$&  Fourier & 0 & 1 & 3 & 40 & {n.c.} & {n.c.} & 1 & 8 & 25 & 21 & 113 \\
 &symmetric chain & 1 & 3 & 11 & 28 & 25 & 119 & 3 & 6 & 28 & 30 & 125 \\
& Landau chain & 2 & 2 & 1 & 1 & 2 & 1 & 8 & 43 & 150 & 298 & 758 \\
 \midrule
$\Delta E_\text{k}$&Fourier & -12 & -14 & -10 & -133 & {n.c.} & {n.c.} & -16 & -11 & -2 & -3 & -8 \\
& symmetric chain & 0 & -3 & 3 & 13 & 18 & 34 & -2 & 3 & 9 & 10 & 6 \\
& Landau chain & -3 & -3 & -1 & 2 & 8 & 32 & 2 & 3 & 7 & 17 & 12 \\
\midrule
\midrule
 $B=100\,B_0$ & $d$ (bohr) & & {0.1} & {0.2} & {0.4} & {0.5} & {0.8} & {0.1} & {0.2} & {0.4} & {0.5} & {0.8} \\
\midrule
$\Delta E_\text{var}$& Fourier & 10 & 4 & 13 & 145 & 54 & 48 & 9 & 11 & 71 & 205 & 52 \\ 
&symmetric chain & 3 & 4 & 8 & 67 & 525 & 51 & 4 & 8 & 9 & 15 & 24 \\
& Landau chain & 7 & 8 & 7 & 8 & 8 & 5 & 10 & 11 & 31 & 38 & 158 \\
 \midrule
$\Delta E_\text{k}$ & Fourier & -91 & -59 & -53 & -33 & -59 & -41 & -110 & -74 & -56 & -95 & -72 \\
& symmetric chain & 0 & -7 & -11 & -3 & -20 & -11 & -7 & 1 & 0 & -24 & -7 \\
& Landau chain & -1 & -5 & -11 & -5 & -13 & -18 & -7 & -12 & -12 & -22 & -5 \\
\bottomrule
\end{tabular}
\par\smallskip{\scriptsize n.c.: not converged.}
\end{table}

\FloatBarrier

\subsection{Structure of the triplet H$_2$ molecule}
\begin{figure}[!htb]
  \centering
  \includegraphics[height=3.4cm]{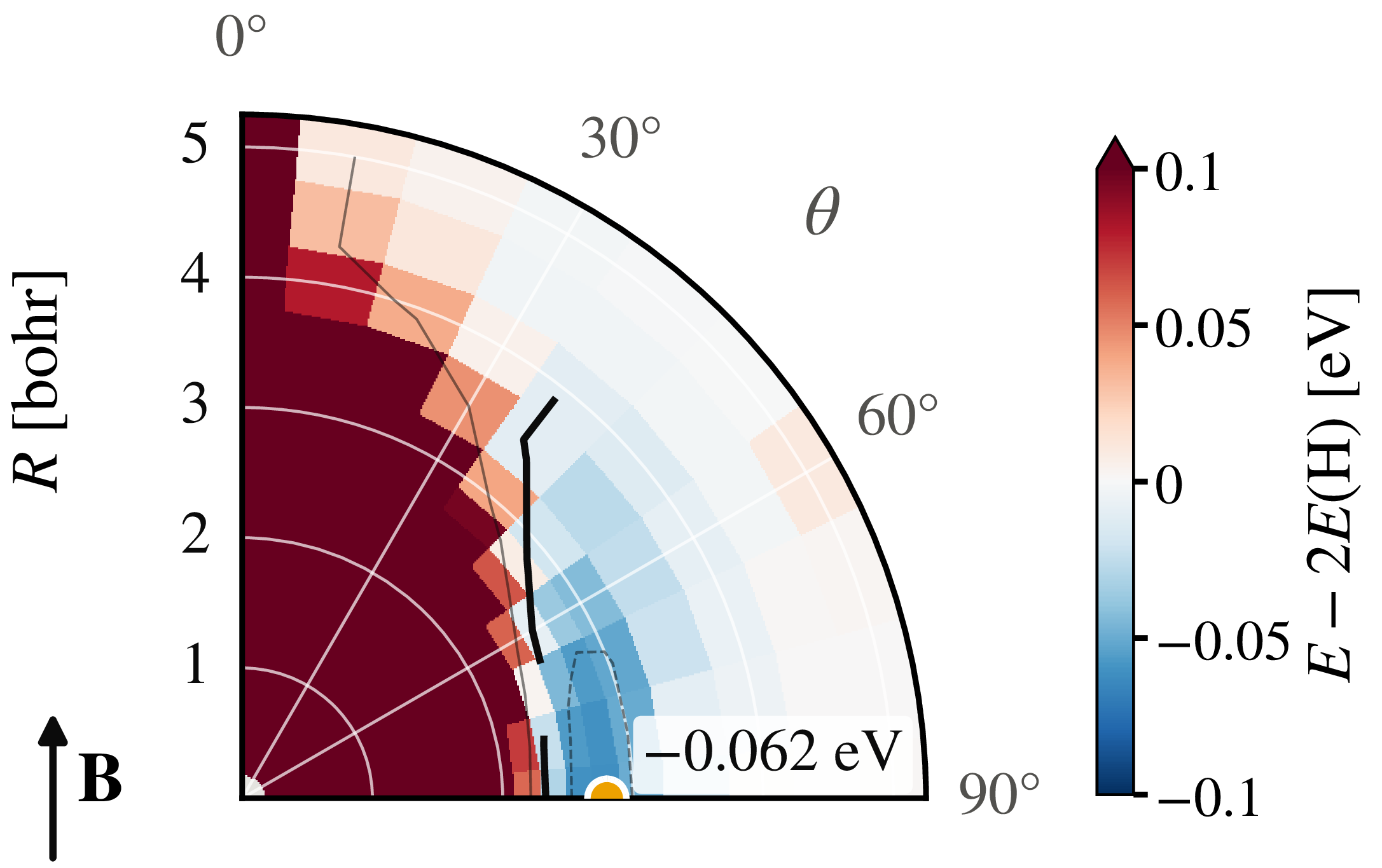}\hfill
  \includegraphics[height=3.4cm]{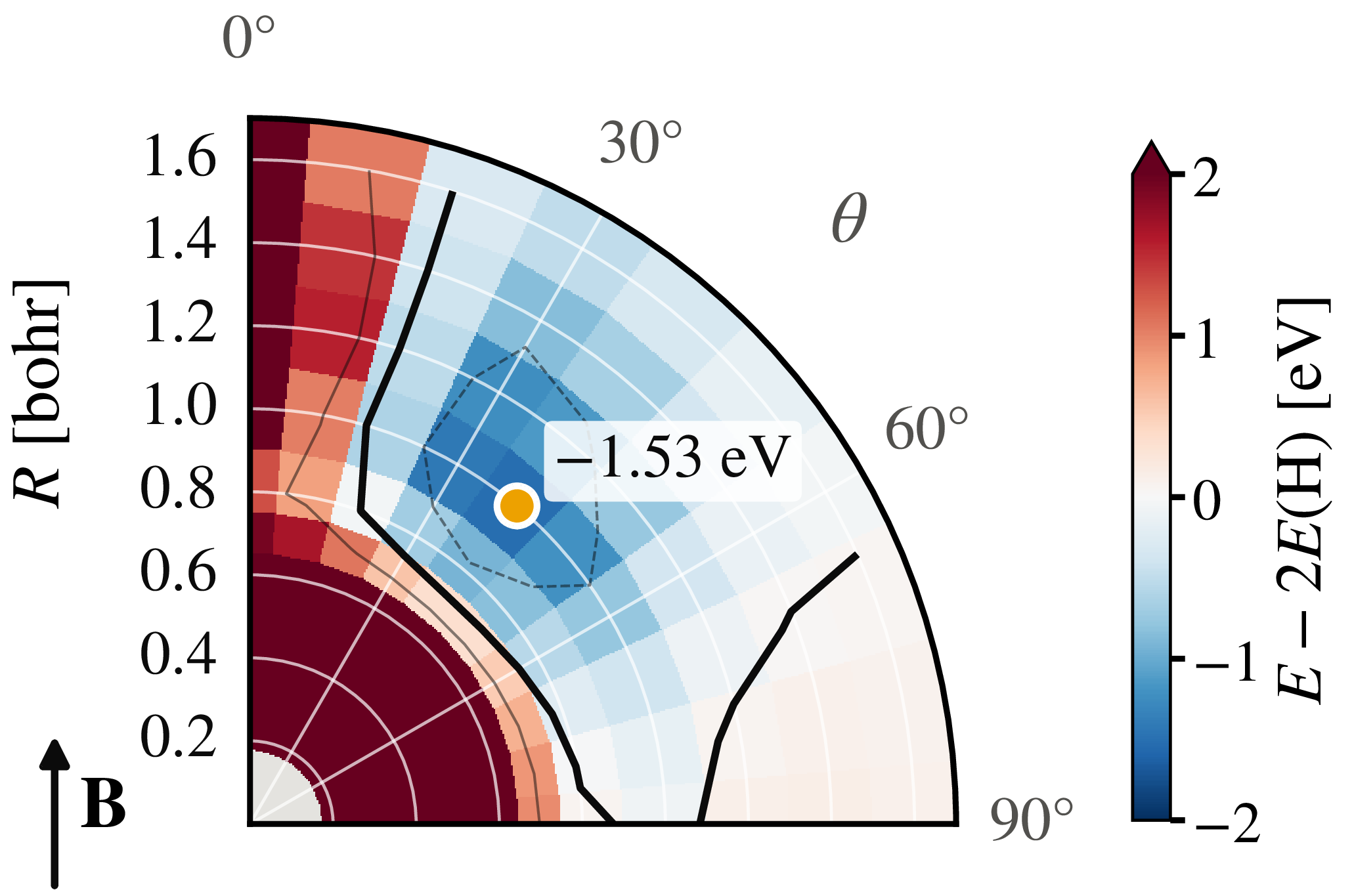}\hfill
  \includegraphics[height=3.4cm]{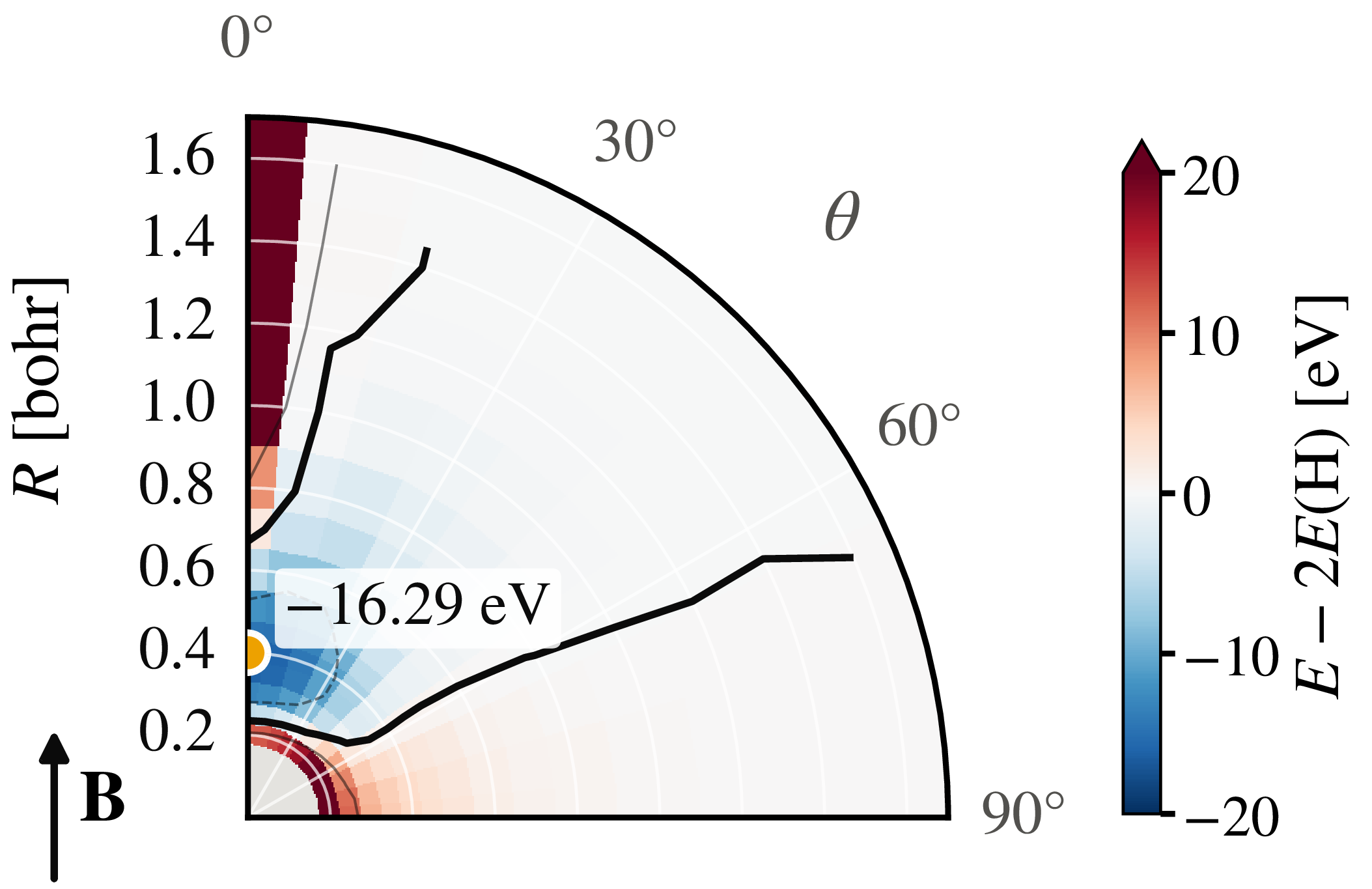}
  \caption{Energy of triplet \ce{H2} relative to two hydrogen atoms, $E-2E(\mathrm{H})$, as a function of the bond
    length $R$ (radial coordinate) and the angle $\theta$ between the bond axis and the field (vertical) at
    $B=1$, 10 and $100\,B_0$ (left to right). Blue: bound relative to two H atoms; thick black line: $E=2E(\mathrm{H})$.
    Note the change in the color code and the displayed distance between the plots.
  }
  \label{fig:H2_polar}
\end{figure}

The triplet H$_2$ molecule is not bound in the absence of a magnetic field.
It was used to showcase the perpendicular bonding mechanism in Ref.~\citenum{Lange2012} at $B\approx 1 B_0$.
In this case the molecule oriented perpendicular to the field axis is bound, but dissociates if oriented parallel to the field.
For higher magnetic fields the minimum structure changes from perpendicular at $B=1B_0$ over tilted at $B=10B_0$ to finally parallel at $B=100B_0$.
Simultaneously the bond length shrinks from 2.8 bohr over 1.0 bohr to 0.4 bohr at $B=100B_0$.
Fig.~\ref{fig:H2_polar} shows the polar plots for the three magnetic field strengths, confirming similar findings of Kubo.\cite{Kubo2007}
Computations were performed with threshold $\epsilon=10^{-4}$ and the plots were generated using $E_k$, so the expected errors are on the order of $\mathrm{meV}$ at $B=100B_0$, compared to the eV scale of the plot.
For triplet \ce{H2}, the parallel orientation is disfavored compared to the tilted ones at $B=1$ and $10\,B_0$, whereas at $100\,B_0$ it is the most stable.

\FloatBarrier
\subsection{Structure of the quartet H$_3$ molecule}

Table~\ref{tab:H3_minima} lists the minimum structures of quartet \ce{H3} found at $B=1$, 10, 100, 425 and $1000\,B_0$.
The energy includes the spin-Zeeman term $-3B/2$, so that a free electron at rest has $E=0$.
At $B=1B_0$ and $B=10B_0$ two minima exist on the PES, a nearly equilateral triangle and a linear chain.
The linear chain at $B=1B_0$ is located in a very shallow minimum and higher in energy than the triangle, while both structures are nearly degenerate at $B=10B_0$.
The angle between the normal of the molecular plane and the field axis increases from $0^\circ$ to $60^\circ$, similar to the linear chains.
At $B=100B_0$ the triangular structure is not stable, and the linear chain is slightly tilted away from the parallel orientation at $18^\circ$.
Even at $B=425B_0 = 10^{12}G$ the linear chain is only approximately parallel to the field axis at $9^{\circ}$.
The bond lengths decrease with increasing field strength from 2.7\,bohr at $B=1\,B_0$ down to 0.16\,bohr at $B=1000\,B_0$.

In contrast to Ref.~\citenum{Nader2019} we found the linear \ce{H3} to be stable also at smaller magnetic fields, if the molecule is tilted away from the field axis.
Their calculations were restricted to the parallel orientation.

\begin{table}[!htb]
\centering
\caption{Minimum structures of quartet \ce{H3} ($k=10$, $\epsilon=10^{-4}$).
The tilt angle is the angle between the field and the plane normal (triangle) or the linear chain axis.
   $E$ and $E-3E(\mathrm{H})$: kernel-consistent energies $E_\mathrm{k}$ of eq~\eqref{eq:ekernel}.
 \ce{H3} geometries optimized with Hellmann--Feynman forces;
  digits according to the estimated uncertainty of $E_\mathrm{k}$.
}
\label{tab:H3_minima}
\footnotesize
\setlength{\tabcolsep}{4pt}
\sisetup{group-digits=none, list-separator={, }, list-pair-separator={, }, list-final-separator={, }}
\newcommand*{\dists}[1]{\numlist[round-mode=places, round-precision=2]{#1}}
\newcommand*{\angs}[1]{\numlist[round-mode=places, round-precision=0]{#1}}
\begin{tabular}{S[table-format=4.2] l S[table-format=-2.5] S[table-format=-3.3] l l S[table-format=2.0, round-mode=places, round-precision=0]}
\toprule
{$B/B_0$} & shape & {$E$/\si{\hartree}} & {$E-3E(\mathrm{H})$/\si{\electronvolt}} & bond distance/\si{\bohr} & bond angles/\si{\degree} & {tilt angle/\si{\degree}} \\
\midrule
1      & triangle     & -2.50240  & -0.242     & \dists{2.726;2.728;2.738} & \angs{59.8;59.9;60.3} & 0.1  \\
       & linear       & -2.49817  & -0.127     & \dists{2.698;2.708}       & \angs{179.7}          & 89.9 \\
\midrule
10     & triangle$^a$ & -5.3608   & -3.20     & \dists{1.005;1.006;1.026} & \angs{59.3;59.4;61.3} & 60.1 \\
       & linear       & -5.3571   & -3.09     & \dists{0.996;0.996}       & \angs{179.5}          & 37.6 \\
\midrule
100    & linear       & -12.398   & -28.00    & \dists{0.387;0.387}       & \angs{179.9}          & 18.4 \\
\midrule
425.44 & linear       & -20.95    & -83.4     & \dists{0.220;0.220}       & \angs{180.0}          & 8.9  \\
\midrule
1000   & linear       & -28.37    & -146.6     & \dists{0.161;0.161}       & \angs{180.0}          & 0.2  \\
1000$^b$& linear       & -28.39    & {---}   & \dists{0.168;0.168}       & \angs{180.0}          & 0  \\
\bottomrule
\end{tabular}\\
$^a$Isosceles; apex (\ang{61}) toward the field projection onto the plane.
$^b$ from Ref.~\citenum{Nader2019} using a correlated trial wave function.
\end{table}

\FloatBarrier

\section{Summary}
\label{sec:summary}

We inverted the complete magnetic kinetic operator in MRA Hartree--Fock
calculations, thereby removing the orbital Zeeman and diamagnetic terms
from the potential. Its Green's function was applied either as a sum
over Fourier modes or as a chain of one-dimensional Gaussian convolutions
separated by phase multiplications. Both approaches were compared with
the Mehler kernel, which retains the Zeeman term in the potential.
The best performance and accuracy was achieved with the chain kernels.

For H, \ce{H2+}, and He $1s\,2p_{-1}$, calculations using nemos with
$\epsilon=10^{-5}$ reproduce the reference energies within
4\,\si{\micro\hartree} with both the chain and Fourier kernels up to
$10\,B_0$. At $100\,B_0$, the chain-kernel error remains below
4\,\si{\micro\hartree} for atoms at the gauge origin. The Fourier kernel becomes less accurate for nuclei displaced from the
field axis, whereas the Mehler kernel loses accuracy with increasing
field strength, with errors of 0.17--1.5\,\si{\milli\hartree} for atoms
at the gauge origin at $100\,B_0$. For all three kernels,
nemos generally yield more accurate results than bare orbitals.

Translations along the field leave the energy unchanged to within a few microhartree, except for He with the Fourier kernel at 100\,$B_0$ (Table~S2). Displacements perpendicular to the field introduce a
magnetic translation phase into the orbitals, with the wave number
$BR_\perp/2$, thereby increasing the numerical error in the kinetic
energy and the memory requirements. The total energy, computed via the
kernel-consistent energy with the chain kernels, remains within
a few tens of \si{\micro\hartree} at $\epsilon=10^{-5}$ in all cases.

As applications, we tracked the evolution of the minimum-energy geometry
of triplet \ce{H2} from a perpendicular orientation at $1\,B_0$, through
a tilted configuration at $10\,B_0$, to a parallel orientation at
$100\,B_0$, in agreement with Kubo,\cite{Kubo2007} and determined the
minimum-energy structures of quartet \ce{H3}. At $B=B_0$ and $10\,B_0$,
the triangular structure lies lower in energy than the linear chain,
whereas at $100\,B_0$ the linear chain is bound by 1.03\,\si{\hartree}
relative to three isolated hydrogen atoms. With increasing field strength,
the linear structure progressively aligns with the field, from $18^\circ$ at
$100\,B_0$ and $9^\circ$ at $425\,B_0$ ($10^{12}\,\mathrm{G}$)
to $0^\circ$ at $1000\,B_0$.

\section*{Data Availability}
The data behind all tables and figures of this article and its Supporting Information (znemo input and output
files, summary tables, reference energies, and the provenance of the binaries) are openly available on Zenodo at
\url{https://doi.org/10.5281/zenodo.25003870} under the CC BY 4.0 license. The program znemo is part of MADNESS,
\url{https://github.com/m-a-d-n-e-s-s/madness}, branch magnetic-kernel, commit 65b37404b.

\begin{acknowledgement}
Armen Harutyunyan acknowledges financial support from the Higher Education and Science Committee of the Republic of Armenia under Grant~24LCG-1C004 and mobility funding from the Erasmus+ International Credit Mobility programme. He thanks Yerevan State University and Humboldt-Universit\"at zu Berlin for facilitating the research visit, and the Institute of Chemistry at Humboldt-Universit\"at zu Berlin for hosting him.
The authors acknowledge the use of Claude Opus 5.5 (Anthropic) for assistance with language editing and checking of the manuscript. The authors reviewed the outputs and take full responsibility for the content of this work.
\end{acknowledgement}

\begin{suppinfo}
Energies of H displaced from the gauge origin at
$\epsilon=10^{-4}$ (Table~S1); energies of H, H$_2^+$ and He displaced along the field (Table~S2); details of the numerical parameters, including kernel precision, nuclear smoothing, proper-time quadrature, and the chain and Fourier kernel implementations.
\end{suppinfo}

\providecommand{\latin}[1]{#1}
\makeatletter
\providecommand{\doi}
  {\begingroup\let\do\@makeother\dospecials
  \catcode`\{=1 \catcode`\}=2 \doi@aux}
\providecommand{\doi@aux}[1]{\endgroup\texttt{#1}}
\makeatother
\providecommand*\mcitethebibliography{\thebibliography}
\csname @ifundefined\endcsname{endmcitethebibliography}
  {\let\endmcitethebibliography\endthebibliography}{}

\clearpage
\appendix
\renewcommand{\thetable}{S\arabic{table}}\setcounter{table}{0}
\renewcommand{\thefigure}{S\arabic{figure}}\setcounter{figure}{0}
\renewcommand{\thesection}{S\arabic{section}}\setcounter{section}{0}
\renewcommand{\theequation}{S\arabic{equation}}\setcounter{equation}{0}
\section*{Supporting Information}
\sisetup{group-digits=none}

\begin{table}[!htbp]
\centering
\caption{As Table~\ref{tab:trans-h}, at $\epsilon=10^{-4}$
(no calculations at $\kappa=25$). Difference from the reference energy
(\si{\micro\hartree}) of H displaced from the gauge origin by $d$ along
$x$ or $y$ (nemos). Landau chain in the gauge $\mathbf{A}=(-By,0,0)$.
Reference: Kravchenko \latin{et al.}\cite{Kravchenko1996}}
\label{tab:trans-h-e4}
\footnotesize
\setlength{\tabcolsep}{4pt}
\begin{tabular}{ll*{9}{R}}
\toprule
 & & \text{origin} & \multicolumn{4}{c}{along $x$} & \multicolumn{4}{c}{along $y$} \\
\cmidrule(lr){3-3}\cmidrule(lr){4-7}\cmidrule(lr){8-11}
 & $\kappa=Bd/2$ & 0 & 5 & 10 & 20 & 40 & 5 & 10 & 20 & 40 \\
\midrule
\multicolumn{2}{l}{$B=10\,B_0$, $d$ (bohr)}
 & & 1 & 2 & 4 & 8 & 1 & 2 & 4 & 8 \\
\addlinespace
$\Delta E_\mathrm{var}$
 & Fourier         &   3 &  37 &  84 & 1416 & \text{n.c.} &  35 &  396 &  526 &  3207 \\
 & symmetric chain &   8 &  56 & 411 &  542 & 3312        &  46 &  137 &  744 &  3790 \\
 & Landau chain    &  16 &  19 &  21 &   19 &   22        & 124 &  757 & 5012 & 40144 \\
\addlinespace
$\Delta E_\mathrm{k}$
 & Fourier         & -58 & -96 & -79 & -483 & \text{n.c.} & -131 & -112 & -223 & -166 \\
 & symmetric chain &   1 & -52 & -60 &  -82 &  273        &  -23 &  -39 & -133 &  -46 \\
 & Landau chain    &  -4 & -26 & -27 &   47 &  390        &  -39 & -101 &  -78 &  192 \\
\midrule
\multicolumn{2}{l}{$B=100\,B_0$, $d$ (bohr)}
 & & 0.1 & 0.2 & 0.4 & 0.8 & 0.1 & 0.2 & 0.4 & 0.8 \\
\addlinespace
$\Delta E_\mathrm{var}$
 & Fourier         &  220 & 294 & 831 & 3134 & 1420 & 306 & 354 &  505 & 1064 \\
 & symmetric chain &  331 & 290 & 365 &  662 & 1176 & 584 & 505 &  894 & 1005 \\
 & Landau chain    & 2732 & 685 & 692 &  509 &  404 & 905 & 856 & 1963 & 3304 \\
\addlinespace
$\Delta E_\mathrm{k}$
 & Fourier         & -278 & -193 & -185 & -209 & -149 & -295 & -295 & -361 &   48 \\
 & symmetric chain &  -17 &   -3 &  -19 &  -80 &  -43 &  -12 &  -33 &  -48 & -281 \\
 & Landau chain    &  -11 &   -1 &  -41 &   20 &  -83 &   38 &   -5 &  277 & -105 \\
\bottomrule
\end{tabular}

\smallskip
{\scriptsize n.c.: not converged.}
\end{table}

\begin{table}[!htbp]
\centering
\caption{Difference from the reference energy, $\Delta E_\mathrm{var}$
(\si{\micro\hartree}), of H, H$_2^+$ (at $45^\circ$) and He $1s\,2p_{-1}$
displaced from the gauge origin by $d$ along the field (nemos,
$\epsilon=10^{-5}$). References: Kravchenko \latin{et al.}\cite{Kravchenko1996}
(H), Baye \latin{et al.}\cite{Baye2009} (H$_2^+$), Ivanov and
Schmelcher\cite{Ivanov2000} (He).}
\label{tab:trans-z-e5}
\footnotesize
\setlength{\tabcolsep}{6pt}
\begin{tabular}{lrl*{4}{R}}
\toprule
 & & & \text{origin} & \multicolumn{3}{c}{$d$ (bohr) along $z$} \\
\cmidrule(lr){4-4}\cmidrule(lr){5-7}
 & $B/B_0$ & kernel & 0 & 1 & 2 & 4 \\
\midrule
H        & 1   & chain   &    0.1 &    0.9 &    3.1 &    0.9 \\
         &     & Fourier &    0.1 &   -0.9 &   -0.5 &   -1.0 \\
\addlinespace
         & 10  & chain   &    0.8 &    1.5 &   -1.0 &    1.5 \\
         &     & Fourier &    0.4 &    1.1 &   -1.3 &    1.1 \\
\addlinespace
         & 100 & chain   &    2.9 &    3.6 &    3.4 &    3.4 \\
         &     & Fourier &    9.9 &   11.8 &   10.9 &   11.6 \\
\midrule
H$_2^+$  & 1   & chain   &    2.1 &    2.4 & \text{--} & \text{--} \\
         &     & Fourier &    0.8 &    0.4 & \text{--} & \text{--} \\
\addlinespace
         & 10  & chain   &    3.9 &    0.7 & \text{--} & \text{--} \\
         &     & Fourier &   -0.5 &   -0.3 & \text{--} & \text{--} \\
\addlinespace
         & 100 & chain   & -621.9 & -622.2 & \text{--} & \text{--} \\
         &     & Fourier & -617.0 & -616.4 & \text{--} & \text{--} \\
\midrule
He       & 1   & chain   &    2.6 &   -0.5 &    2.6 &    6.5 \\
         &     & Fourier &    0.8 &   -0.9 &    1.3 &   -0.9 \\
\addlinespace
         & 10  & chain   &    1.8 &    0.6 &    2.2 &    1.8 \\
         &     & Fourier &    3.5 &    3.3 &    3.6 &    3.3 \\
\addlinespace
         & 100 & chain   &    3.5 &    4.6 &    2.6 &    2.7 \\
         &     & Fourier &   79.0 &  118.1 &  134.6 &  117.5 \\
\bottomrule
\end{tabular}
\end{table}

\FloatBarrier

\appendix

\section{Numerical parameters}
\label{sec:numparams}
All kernel parameters are derived from two user inputs, the truncation threshold $\epsilon$ (\texttt{thresh}) of the
orbitals and the precision $\epsilon_\mathrm{p}$ (\texttt{eprec}) of the smoothed nuclear potential, together with the
field, the nuclei and the simulation cell.

\paragraph{Kernel precision and smoothing radii.} The Green's function is applied to the precision
$\epsilon_\mathrm k=10^{-3}\epsilon$, as the BSH operators of MADNESS. The smoothing radius $c_A$ of each nucleus follows
from $\epsilon_\mathrm{p}$ by eq~\eqref{eq:smoothing_radius}, and the smallest length scale of the problem is
$\ell_\mathrm{min}=\min(1,\min_Ac_A)$.

\paragraph{Proper-time quadrature.} The integral over $t$ is discretized with the trapezoid rule in $u=\ln t$. For
every spectral component the integrand is $e^{u-\kappa e^u}$, and by Poisson summation the relative error of the rule
with step $h$ is about $(4\pi/\sqrt h)\,e^{-\pi^2/h}$, independent of $\kappa$; $h$ is the solution of
$(4\pi/\sqrt h)\,e^{-\pi^2/h}=\epsilon_\mathrm k$, found by fixed-point iteration. The nodes run from $t_\mathrm{min}$ to
$t_\mathrm{max}=-\ln\epsilon_\mathrm k/(B/2-E)$, where the slowest component has decayed to $\epsilon_\mathrm k$.
The interval $[0,t_\mathrm{min}]$ is replaced by the term $t_\mathrm{min}f$; its weight is the sum of the nodes
cut below $\ln t_\mathrm{min}$, $t_\mathrm{min}\,(h/2)\coth(h/2)$. For a right-hand side with a nuclear cusp,
\begin{equation}
  t_\mathrm{min}=\tfrac14\ell_\mathrm{min}^2 ;
\end{equation}
the term $t_\mathrm{min}f$ then shifts the energy by about $-1.79\,(t_\mathrm{min}/\ell_\mathrm{min}^2)^2$, i.e.\
by about 10\,\% of the smoothing error, since both scale as $Z^2\rho(0)\ell_\mathrm{min}^3$. For the cusp-free
right-hand sides $F_i$ of the nemo approach the short-time error is $-\tfrac12t_\mathrm{min}^2C$ with
$C=\max_i\langle F_i|\hat T_B-E_i|F_i\rangle=\max_i\big[\tfrac12\|\pib F_i\|^2-E_i\|F_i\|^2\big]$, and
\begin{equation}
  t_\mathrm{min}=\max\Big(\tfrac14\ell_\mathrm{min}^2,\;\sqrt{2\epsilon_\mathrm k/C}\Big),
\end{equation}
re-evaluated in every iteration, since $C$ grows as the orbitals contract.

\paragraph{Chain kernels.} Relative to the lowest Landau level the excited levels decay as $e^{-|B|t}$; beyond
\begin{equation}
  t_\mathrm{LLL}=-\ln\epsilon_\mathrm k/|B|
\end{equation}
they are below $\epsilon_\mathrm k$, and only the free $z$ motion is propagated. Each propagation step is split into
sub-steps with $|B|\delta t\le2$ (Section~\ref{sec:chain-impl}).

\paragraph{Fourier kernel.} The orbitals and $G_Bf$ decay across the field as $e^{-|B|r_\perp^2/4}$; for nuclei near
the field axis they are negligible beyond
\begin{equation}
  r_\mathrm{cut}=1.5\sqrt{8\ln(1/\epsilon)/|B|},\qquad r_\mathrm{taper}=\min(0.5,\,r_\mathrm{cut}/4).
  \label{eq:rcut}
\end{equation}
In the calculations with nuclei away from the axis, $r_\mathrm{cut}$ was set in the input to this value
plus $\max_A r_{\perp,A}$, the largest distance of a nucleus from the axis; $r_\mathrm{taper}$ and all quantities below
follow from it.
The Landau-gauge function $e^{-iBxy/2}f$ is taken to lie within
$|x|,|y|<r_\mathrm{ext}=r_\mathrm{cut}+3r_\mathrm{taper}$. The $y$ direction is treated as periodic with period
$P=\min(2W,\,4r_\mathrm{ext})$, $W$ the width of the cell, which keeps the periodic images of $f$ and $G_Bf$ apart.
In the back-transformation each plane wave $e^{iqy}$ carries the window
$\tfrac12\operatorname{erfc}\big[(|y|-r_\mathrm{cut}-9r_\mathrm{taper})/r_\mathrm{taper}\big]$, so that every term of
the sum over $q$ is local in $y$; the gauge phase itself is applied without a cutoff.
The mode spacing is
\begin{equation}
  \Delta q=2\pi/P .
\end{equation}
The wave-number window $|q|\le q_\mathrm{max}$ must contain the wave numbers of the phase,
up to $|B|L/2$ with $L=\min(W/2,\,r_\mathrm{ext})$, and those of the nuclear cusps of the right-hand side, up to a
cutoff $Q$, shifted by the phase $|BX_A|/2$ at the nucleus:
\begin{equation}
  q_\mathrm{max}=\max\Big(\tfrac12|B|L,\;Q+\tfrac12|B|\max_A|X_A|\Big).
  \label{eq:qmax}
\end{equation}
The shift $\tfrac12|BX_A|$ is half of what a nucleus at $X_A$ needs: in the Landau gauge of the kernel a
function centred there has the $y$ wave number $-BX_A$ (guiding centre $X_q=-q/B$). 
The calculations reported here use the formula as given; the resulting
underestimation of $q_{\max}$ affects the Fourier-kernel results for H
displaced along $x$ at $B=10\,B_0$ (Section~\ref{sec:translation}).

$Q$ is set by the cusp strength $S=\sum_A\min(2,Z_A)\,Z_A^2\rho_A(0)$, with the field-dependent density at the nucleus
$\rho_A(0)=Z_A^3g(|B|/Z_A^2)/\pi$ of Section~\ref{sec:smoothing}. For a bare right-hand side $V\psi$, cutting the
modes $|q|>Q$ raises the energy by $\tfrac43S/Q^3$; this is set to one third of the empirical precision floor of the
Fourier kernel, $79\,\si{\micro\hartree}\,S^{0.75}(\epsilon/10^{-4})^{0.69}$ (fitted to H at $B=1$-$100\,B_0$), giving
$Q=\big[4S/(79\,\si{\micro\hartree}\,S^{0.75}(\epsilon/10^{-4})^{0.69})\big]^{1/3}$. For a cusp-free right-hand side
the leading non-smooth term costs $\tfrac{32}{45}Z^2|\mathbf d|^2/Q^5$ with $|\mathbf d|^2\le2n_A\rho_A(0)$; requiring
$0.1\epsilon$ gives $Q=\big[64S/(4.5\,\epsilon)\big]^{1/5}$.
In all Fourier-kernel calculations presented in Section~5, $q_{\max}$ was obtained from Eq.~\eqref{eq:qmax} using this value of $Q$.


\begin{mcitethebibliography}{50}
\providecommand*\natexlab[1]{#1}
\providecommand*\mciteSetBstSublistMode[1]{}
\providecommand*\mciteSetBstMaxWidthForm[2]{}
\providecommand*\mciteBstWouldAddEndPuncttrue
  {\def\EndOfBibitem{\unskip.}}
\providecommand*\mciteBstWouldAddEndPunctfalse
  {\let\EndOfBibitem\relax}
\providecommand*\mciteSetBstMidEndSepPunct[3]{}
\providecommand*\mciteSetBstSublistLabelBeginEnd[3]{}
\providecommand*\EndOfBibitem{}
\mciteSetBstSublistMode{f}
\mciteSetBstMaxWidthForm{subitem}{(\alph{mcitesubitemcount})}
\mciteSetBstSublistLabelBeginEnd
  {\mcitemaxwidthsubitemform\space}
  {\relax}
  {\relax}

\bibitem[Lai(2001)]{Lai2001}
Lai,~D. Matter in strong magnetic fields. \emph{Rev. Mod. Phys.} \textbf{2001},
  \emph{73}, 629--662\relax
\mciteBstWouldAddEndPuncttrue
\mciteSetBstMidEndSepPunct{\mcitedefaultmidpunct}
{\mcitedefaultendpunct}{\mcitedefaultseppunct}\relax
\EndOfBibitem
\bibitem[Harding and Lai(2006)Harding, and Lai]{Harding2006}
Harding,~A.~K.; Lai,~D. Physics of strongly magnetized neutron stars.
  \emph{Rep. Prog. Phys.} \textbf{2006}, \emph{69}, 2631--2708\relax
\mciteBstWouldAddEndPuncttrue
\mciteSetBstMidEndSepPunct{\mcitedefaultmidpunct}
{\mcitedefaultendpunct}{\mcitedefaultseppunct}\relax
\EndOfBibitem
\bibitem[Kaspi and Beloborodov(2017)Kaspi, and Beloborodov]{Kaspi2017}
Kaspi,~V.~M.; Beloborodov,~A.~M. Magnetars. \emph{Annu. Rev. Astron.
  Astrophys.} \textbf{2017}, \emph{55}, 261--301\relax
\mciteBstWouldAddEndPuncttrue
\mciteSetBstMidEndSepPunct{\mcitedefaultmidpunct}
{\mcitedefaultendpunct}{\mcitedefaultseppunct}\relax
\EndOfBibitem
\bibitem[Lai \latin{et~al.}(1992)Lai, Salpeter, and Shapiro]{Lai1992}
Lai,~D.; Salpeter,~E.~E.; Shapiro,~S.~L. Hydrogen molecules and chains in a
  superstrong magnetic field. \emph{Phys. Rev. A} \textbf{1992}, \emph{45},
  4832--4847\relax
\mciteBstWouldAddEndPuncttrue
\mciteSetBstMidEndSepPunct{\mcitedefaultmidpunct}
{\mcitedefaultendpunct}{\mcitedefaultseppunct}\relax
\EndOfBibitem
\bibitem[Lange \latin{et~al.}(2012)Lange, Tellgren, Hoffmann, and
  Helgaker]{Lange2012}
Lange,~K.~K.; Tellgren,~E.~I.; Hoffmann,~M.~R.; Helgaker,~T. A Paramagnetic
  Bonding Mechanism for Diatomics in Strong Magnetic Fields. \emph{Science}
  \textbf{2012}, \emph{337}, 327--331\relax
\mciteBstWouldAddEndPuncttrue
\mciteSetBstMidEndSepPunct{\mcitedefaultmidpunct}
{\mcitedefaultendpunct}{\mcitedefaultseppunct}\relax
\EndOfBibitem
\bibitem[Lai and Salpeter(1997)Lai, and Salpeter]{Lai1997}
Lai,~D.; Salpeter,~E.~E. Hydrogen Phases on the Surfaces of a Strongly
  Magnetized Neutron Star. \emph{Astrophys. J.} \textbf{1997}, \emph{491},
  270--285\relax
\mciteBstWouldAddEndPuncttrue
\mciteSetBstMidEndSepPunct{\mcitedefaultmidpunct}
{\mcitedefaultendpunct}{\mcitedefaultseppunct}\relax
\EndOfBibitem
\bibitem[Potekhin(2014)]{Potekhin2014}
Potekhin,~A.~Y. Atmospheres and radiating surfaces of neutron stars.
  \emph{Phys.-Usp.} \textbf{2014}, \emph{57}, 735--770\relax
\mciteBstWouldAddEndPuncttrue
\mciteSetBstMidEndSepPunct{\mcitedefaultmidpunct}
{\mcitedefaultendpunct}{\mcitedefaultseppunct}\relax
\EndOfBibitem
\bibitem[Larsen(1982)]{Larsen1982}
Larsen,~D.~M. Hydrogen molecular ion in a magnetic field. \emph{Phys. Rev. A}
  \textbf{1982}, \emph{25}, 1295--1304\relax
\mciteBstWouldAddEndPuncttrue
\mciteSetBstMidEndSepPunct{\mcitedefaultmidpunct}
{\mcitedefaultendpunct}{\mcitedefaultseppunct}\relax
\EndOfBibitem
\bibitem[Lai and Salpeter(1996)Lai, and Salpeter]{Lai1996}
Lai,~D.; Salpeter,~E.~E. Hydrogen molecules in a superstrong magnetic field:
  Excitation levels. \emph{Phys. Rev. A} \textbf{1996}, \emph{53},
  152--167\relax
\mciteBstWouldAddEndPuncttrue
\mciteSetBstMidEndSepPunct{\mcitedefaultmidpunct}
{\mcitedefaultendpunct}{\mcitedefaultseppunct}\relax
\EndOfBibitem
\bibitem[Neuhauser \latin{et~al.}(1987)Neuhauser, Koonin, and
  Langanke]{Neuhauser1987}
Neuhauser,~D.; Koonin,~S.~E.; Langanke,~K. Structure of matter in strong
  magnetic fields. \emph{Phys. Rev. A} \textbf{1987}, \emph{36},
  4163--4175\relax
\mciteBstWouldAddEndPuncttrue
\mciteSetBstMidEndSepPunct{\mcitedefaultmidpunct}
{\mcitedefaultendpunct}{\mcitedefaultseppunct}\relax
\EndOfBibitem
\bibitem[Miller and Neuhauser(1991)Miller, and Neuhauser]{Miller1991}
Miller,~M.~C.; Neuhauser,~D. Atoms in very strong magnetic fields. \emph{Mon.
  Not. R. Astron. Soc.} \textbf{1991}, \emph{253}, 107--122\relax
\mciteBstWouldAddEndPuncttrue
\mciteSetBstMidEndSepPunct{\mcitedefaultmidpunct}
{\mcitedefaultendpunct}{\mcitedefaultseppunct}\relax
\EndOfBibitem
\bibitem[Jones \latin{et~al.}(1996)Jones, Ortiz, and Ceperley]{Jones1996}
Jones,~M.~D.; Ortiz,~G.; Ceperley,~D.~M. Hartree-Fock studies of atoms in
  strong magnetic fields. \emph{Phys. Rev. A} \textbf{1996}, \emph{54},
  219--231\relax
\mciteBstWouldAddEndPuncttrue
\mciteSetBstMidEndSepPunct{\mcitedefaultmidpunct}
{\mcitedefaultendpunct}{\mcitedefaultseppunct}\relax
\EndOfBibitem
\bibitem[Ivanov and Schmelcher(1999)Ivanov, and Schmelcher]{Ivanov1999}
Ivanov,~M.~V.; Schmelcher,~P. Ground state of the carbon atom in strong
  magnetic fields. \emph{Phys. Rev. A} \textbf{1999}, \emph{60},
  3558--3568\relax
\mciteBstWouldAddEndPuncttrue
\mciteSetBstMidEndSepPunct{\mcitedefaultmidpunct}
{\mcitedefaultendpunct}{\mcitedefaultseppunct}\relax
\EndOfBibitem
\bibitem[Thirumalai and Heyl(2009)Thirumalai, and Heyl]{Thirumalai2009}
Thirumalai,~A.; Heyl,~J.~S. Hydrogen and helium atoms in strong magnetic
  fields. \emph{Phys. Rev. A} \textbf{2009}, \emph{79}, 012514\relax
\mciteBstWouldAddEndPuncttrue
\mciteSetBstMidEndSepPunct{\mcitedefaultmidpunct}
{\mcitedefaultendpunct}{\mcitedefaultseppunct}\relax
\EndOfBibitem
\bibitem[Kravchenko and Liberman(1997)Kravchenko, and Liberman]{Kravchenko1997}
Kravchenko,~Y.~P.; Liberman,~M.~A. Ground state of the hydrogen molecule in a
  strong magnetic field. \emph{Phys. Rev. A} \textbf{1997}, \emph{56},
  R2510--R2513\relax
\mciteBstWouldAddEndPuncttrue
\mciteSetBstMidEndSepPunct{\mcitedefaultmidpunct}
{\mcitedefaultendpunct}{\mcitedefaultseppunct}\relax
\EndOfBibitem
\bibitem[Lehtola \latin{et~al.}(2019)Lehtola, Dimitrova, and
  Sundholm]{Lehtola2019}
Lehtola,~S.; Dimitrova,~M.; Sundholm,~D. Fully numerical electronic structure
  calculations on diatomic molecules in weak to strong magnetic fields.
  \emph{Mol. Phys.} \textbf{2020}, \emph{118}, e1597989\relax
\mciteBstWouldAddEndPuncttrue
\mciteSetBstMidEndSepPunct{\mcitedefaultmidpunct}
{\mcitedefaultendpunct}{\mcitedefaultseppunct}\relax
\EndOfBibitem
\bibitem[Medin and Lai(2006)Medin, and Lai]{Medin2006}
Medin,~Z.; Lai,~D. Density-functional-theory calculations of matter in strong
  magnetic fields. I. Atoms and molecules. \emph{Phys. Rev. A} \textbf{2006},
  \emph{74}, 062507\relax
\mciteBstWouldAddEndPuncttrue
\mciteSetBstMidEndSepPunct{\mcitedefaultmidpunct}
{\mcitedefaultendpunct}{\mcitedefaultseppunct}\relax
\EndOfBibitem
\bibitem[Kravchenko \latin{et~al.}(1996)Kravchenko, Liberman, and
  Johansson]{Kravchenko1996}
Kravchenko,~Y.~P.; Liberman,~M.~A.; Johansson,~B. Exact solution for a hydrogen
  atom in a magnetic field of arbitrary strength. \emph{Phys. Rev. A}
  \textbf{1996}, \emph{54}, 287--305\relax
\mciteBstWouldAddEndPuncttrue
\mciteSetBstMidEndSepPunct{\mcitedefaultmidpunct}
{\mcitedefaultendpunct}{\mcitedefaultseppunct}\relax
\EndOfBibitem
\bibitem[Turbiner and L{\'o}pez~Vieyra(2006)Turbiner, and
  L{\'o}pez~Vieyra]{Turbiner2006}
Turbiner,~A.~V.; L{\'o}pez~Vieyra,~J.~C. One-electron molecular systems in a
  strong magnetic field. \emph{Phys. Rep.} \textbf{2006}, \emph{424},
  309--396\relax
\mciteBstWouldAddEndPuncttrue
\mciteSetBstMidEndSepPunct{\mcitedefaultmidpunct}
{\mcitedefaultendpunct}{\mcitedefaultseppunct}\relax
\EndOfBibitem
\bibitem[Becken \latin{et~al.}(1999)Becken, Schmelcher, and
  Diakonos]{Becken1999}
Becken,~W.; Schmelcher,~P.; Diakonos,~F.~K. The helium atom in a strong
  magnetic field. \emph{J. Phys. B: At. Mol. Opt. Phys.} \textbf{1999},
  \emph{32}, 1557--1584\relax
\mciteBstWouldAddEndPuncttrue
\mciteSetBstMidEndSepPunct{\mcitedefaultmidpunct}
{\mcitedefaultendpunct}{\mcitedefaultseppunct}\relax
\EndOfBibitem
\bibitem[Al-Hujaj and Schmelcher(2003)Al-Hujaj, and Schmelcher]{Al-Hujaj2003}
Al-Hujaj,~O.-A.; Schmelcher,~P. Helium in superstrong magnetic fields.
  \emph{Phys. Rev. A} \textbf{2003}, \emph{67}, 023403\relax
\mciteBstWouldAddEndPuncttrue
\mciteSetBstMidEndSepPunct{\mcitedefaultmidpunct}
{\mcitedefaultendpunct}{\mcitedefaultseppunct}\relax
\EndOfBibitem
\bibitem[Detmer \latin{et~al.}(1997)Detmer, Schmelcher, Diakonos, and
  Cederbaum]{Detmer1997}
Detmer,~T.; Schmelcher,~P.; Diakonos,~F.~K.; Cederbaum,~L.~S. Hydrogen molecule
  in magnetic fields: The ground states of the {$\Sigma$} manifold of the
  parallel configuration. \emph{Phys. Rev. A} \textbf{1997}, \emph{56},
  1825--1838\relax
\mciteBstWouldAddEndPuncttrue
\mciteSetBstMidEndSepPunct{\mcitedefaultmidpunct}
{\mcitedefaultendpunct}{\mcitedefaultseppunct}\relax
\EndOfBibitem
\bibitem[Detmer \latin{et~al.}(1998)Detmer, Schmelcher, and
  Cederbaum]{Detmer1998}
Detmer,~T.; Schmelcher,~P.; Cederbaum,~L.~S. Hydrogen molecule in a magnetic
  field: The lowest states of the {$\Pi$} manifold and the global ground state
  of the parallel configuration. \emph{Phys. Rev. A} \textbf{1998}, \emph{57},
  1767--1777\relax
\mciteBstWouldAddEndPuncttrue
\mciteSetBstMidEndSepPunct{\mcitedefaultmidpunct}
{\mcitedefaultendpunct}{\mcitedefaultseppunct}\relax
\EndOfBibitem
\bibitem[Schmelcher \latin{et~al.}(2001)Schmelcher, Detmer, and
  Cederbaum]{Schmelcher2001}
Schmelcher,~P.; Detmer,~T.; Cederbaum,~L.~S. Excited states of the hydrogen
  molecule in magnetic fields: The triplet {$\Sigma$} states of the parallel
  configuration. \emph{Phys. Rev. A} \textbf{2001}, \emph{64}, 023410\relax
\mciteBstWouldAddEndPuncttrue
\mciteSetBstMidEndSepPunct{\mcitedefaultmidpunct}
{\mcitedefaultendpunct}{\mcitedefaultseppunct}\relax
\EndOfBibitem
\bibitem[Nader \latin{et~al.}(2021)Nader, Turbiner, and
  L{\'o}pez~Vieyra]{Nader2021}
Nader,~D.~J.; Turbiner,~A.~V.; L{\'o}pez~Vieyra,~J.~C. The molecule {H}$_2$ in a
  strong magnetic field revisited. \emph{J. Quant. Spectrosc. Radiat. Transfer}
  \textbf{2021}, \emph{265}, 107545\relax
\mciteBstWouldAddEndPuncttrue
\mciteSetBstMidEndSepPunct{\mcitedefaultmidpunct}
{\mcitedefaultendpunct}{\mcitedefaultseppunct}\relax
\EndOfBibitem
\bibitem[Nader \latin{et~al.}(2019)Nader, L{\'o}pez~Vieyra, and
  Turbiner]{Nader2019}
Nader,~D.~J.; L{\'o}pez~Vieyra,~J.~C.; Turbiner,~A.~V. Existence of the finite
  hydrogenic molecular chain {H}$_3$ and ion {H}$_2^-$ in a strong magnetic
  field. \emph{Phys. Rev. A} \textbf{2019}, \emph{100}, 012508\relax
\mciteBstWouldAddEndPuncttrue
\mciteSetBstMidEndSepPunct{\mcitedefaultmidpunct}
{\mcitedefaultendpunct}{\mcitedefaultseppunct}\relax
\EndOfBibitem
\bibitem[Baye \latin{et~al.}(2009)Baye, Beerst, and Sparenberg]{Baye2009}
Baye,~D.; Joos~de~ter~Beerst,~A.; Sparenberg,~J.-M. Non-aligned hydrogen molecular
  ion in strong magnetic fields. \emph{J. Phys. B: At. Mol. Opt. Phys.}
  \textbf{2009}, \emph{42}, 225102\relax
\mciteBstWouldAddEndPuncttrue
\mciteSetBstMidEndSepPunct{\mcitedefaultmidpunct}
{\mcitedefaultendpunct}{\mcitedefaultseppunct}\relax
\EndOfBibitem
\bibitem[Kubo(2007)]{Kubo2007}
Kubo,~A. The Hydrogen Molecule in Strong Magnetic Fields: Optimizations of
  Anisotropic Gaussian Basis Sets. \emph{J. Phys. Chem. A} \textbf{2007},
  \emph{111}, 5572--5581\relax
\mciteBstWouldAddEndPuncttrue
\mciteSetBstMidEndSepPunct{\mcitedefaultmidpunct}
{\mcitedefaultendpunct}{\mcitedefaultseppunct}\relax
\EndOfBibitem
\bibitem[Tellgren \latin{et~al.}(2008)Tellgren, Soncini, and
  Helgaker]{Tellgren2008}
Tellgren,~E.~I.; Soncini,~A.; Helgaker,~T. Nonperturbative \textit{ab initio}
  calculations in strong magnetic fields using {L}ondon orbitals. \emph{J.
  Chem. Phys.} \textbf{2008}, \emph{129}, 154114\relax
\mciteBstWouldAddEndPuncttrue
\mciteSetBstMidEndSepPunct{\mcitedefaultmidpunct}
{\mcitedefaultendpunct}{\mcitedefaultseppunct}\relax
\EndOfBibitem
\bibitem[Stopkowicz \latin{et~al.}(2015)Stopkowicz, Gauss, Lange, Tellgren, and
  Helgaker]{Stopkowicz2015}
Stopkowicz,~S.; Gauss,~J.; Lange,~K.~K.; Tellgren,~E.~I.; Helgaker,~T.
  Coupled-cluster theory for atoms and molecules in strong magnetic fields.
  \emph{J. Chem. Phys.} \textbf{2015}, \emph{143}, 074110\relax
\mciteBstWouldAddEndPuncttrue
\mciteSetBstMidEndSepPunct{\mcitedefaultmidpunct}
{\mcitedefaultendpunct}{\mcitedefaultseppunct}\relax
\EndOfBibitem
\bibitem[Austad \latin{et~al.}(2020)Austad, Borgoo, Tellgren, and
  Helgaker]{Austad2020}
Austad,~J.; Borgoo,~A.; Tellgren,~E.~I.; Helgaker,~T. Bonding in the helium
  dimer in strong magnetic fields: the role of spin and angular momentum.
  \emph{Phys. Chem. Chem. Phys.} \textbf{2020}, \emph{22}, 23502--23521\relax
\mciteBstWouldAddEndPuncttrue
\mciteSetBstMidEndSepPunct{\mcitedefaultmidpunct}
{\mcitedefaultendpunct}{\mcitedefaultseppunct}\relax
\EndOfBibitem
\bibitem[Irons \latin{et~al.}(2017)Irons, Zemen, and Teale]{Irons2017}
Irons,~T. J.~P.; Zemen,~J.; Teale,~A.~M. Efficient Calculation of Molecular
  Integrals over London Atomic Orbitals. \emph{J. Chem. Theory Comput.}
  \textbf{2017}, \emph{13}, 3636--3649\relax
\mciteBstWouldAddEndPuncttrue
\mciteSetBstMidEndSepPunct{\mcitedefaultmidpunct}
{\mcitedefaultendpunct}{\mcitedefaultseppunct}\relax
\EndOfBibitem
\bibitem[Kitsaras and Stopkowicz(2026)Kitsaras, and Stopkowicz]{Kitsaras2026}
Kitsaras,~M.-P.; Stopkowicz,~S. Exploitation of Complex Abelian Point Groups in
  Quantum-Chemical Calculations. \emph{J. Phys. Chem. A} \textbf{2026},
  \emph{130}, 4683--4692\relax
\mciteBstWouldAddEndPuncttrue
\mciteSetBstMidEndSepPunct{\mcitedefaultmidpunct}
{\mcitedefaultendpunct}{\mcitedefaultseppunct}\relax
\EndOfBibitem
\bibitem[Farhaz \latin{et~al.}(2025)Farhaz, Bischoff, Blaschke, and
  Stopkowicz]{Farhaz2025}
Farhaz,~R.; Bischoff,~F.~A.; Blaschke,~S.; Stopkowicz,~S. Quantification of the
  basis set error for molecules in strong magnetic fields and general
  orientation. \emph{J. Chem. Phys.} \textbf{2025}, \emph{163}, 034308\relax
\mciteBstWouldAddEndPuncttrue
\mciteSetBstMidEndSepPunct{\mcitedefaultmidpunct}
{\mcitedefaultendpunct}{\mcitedefaultseppunct}\relax
\EndOfBibitem
\bibitem[Harrison \latin{et~al.}(2004)Harrison, Fann, Yanai, Gan, and
  Beylkin]{Harrison2004}
Harrison,~R.~J.; Fann,~G.~I.; Yanai,~T.; Gan,~Z.; Beylkin,~G. Multiresolution
  quantum chemistry: Basic theory and initial applications. \emph{J. Chem.
  Phys.} \textbf{2004}, \emph{121}, 11587--11598\relax
\mciteBstWouldAddEndPuncttrue
\mciteSetBstMidEndSepPunct{\mcitedefaultmidpunct}
{\mcitedefaultendpunct}{\mcitedefaultseppunct}\relax
\EndOfBibitem
\bibitem[MAD()]{MADNESSmagnetic}
MADNESS, branch \texttt{magnetic-kernel},
  \url{https://github.com/m-a-d-n-e-s-s/madness/tree/magnetic-kernel}, commit
  \texttt{65b37404bf5d2fb054d905b7ad0656da93c749f2}\relax
\mciteBstWouldAddEndPuncttrue
\mciteSetBstMidEndSepPunct{\mcitedefaultmidpunct}
{\mcitedefaultendpunct}{\mcitedefaultseppunct}\relax
\EndOfBibitem
\bibitem[Harrison(2004)]{Harrison2002}
Harrison,~R.~J. Krylov subspace accelerated inexact Newton method for linear
  and nonlinear equations. \emph{J. Comput. Chem.} \textbf{2004}, \emph{25},
  328--334\relax
\mciteBstWouldAddEndPuncttrue
\mciteSetBstMidEndSepPunct{\mcitedefaultmidpunct}
{\mcitedefaultendpunct}{\mcitedefaultseppunct}\relax
\EndOfBibitem
\bibitem[Alpert \latin{et~al.}(2002)Alpert, Beylkin, Gines, and
  Vozovoi]{alpert}
Alpert,~B.; Beylkin,~G.; Gines,~D.; Vozovoi,~L. Adaptive Solution of Partial
  Differential Equations in Multiwavelet Bases. \emph{J. Comput. Phys.}
  \textbf{2002}, \emph{182}, 149--190\relax
\mciteBstWouldAddEndPuncttrue
\mciteSetBstMidEndSepPunct{\mcitedefaultmidpunct}
{\mcitedefaultendpunct}{\mcitedefaultseppunct}\relax
\EndOfBibitem
\bibitem[Beylkin \latin{et~al.}(2008)Beylkin, Cheruvu, and
  P{\'e}rez]{Beylkin2008}
Beylkin,~G.; Cheruvu,~V.; P{\'e}rez,~F. Fast adaptive algorithms in the
  non-standard form for multidimensional problems. \emph{Appl. Comput. Harmon.
  Anal.} \textbf{2008}, \emph{24}, 354--377\relax
\mciteBstWouldAddEndPuncttrue
\mciteSetBstMidEndSepPunct{\mcitedefaultmidpunct}
{\mcitedefaultendpunct}{\mcitedefaultseppunct}\relax
\EndOfBibitem
\bibitem[Harrison \latin{et~al.}(2016)Harrison, Beylkin, Bischoff, Calvin,
  Fann, Fosso-Tande, Galindo, Hammond, Hartman-Baker, Hill, Jia, Kottmann,
  Yvonne~Ou, Pei, Ratcliff, Reuter, Richie-Halford, Romero, Sekino, Shelton,
  Sundahl, Thornton, Valeev, V{\'a}zquez-Mayagoitia, Vence, Yanai, and
  Yokoi]{Harrison2016}
Harrison,~R.~J.; Beylkin,~G.; Bischoff,~F.~A.; Calvin,~J.~A.; Fann,~G.~I.;
  Fosso-Tande,~J.; Galindo,~D.; Hammond,~J.~R.; Hartman-Baker,~R.; Hill,~J.~C.;
  Jia,~J.; Kottmann,~J.~S.; Ou,~M.-J.~Y.; Pei,~J.; Ratcliff,~L.~E.;
  Reuter,~M.~G.; Richie-Halford,~A.~C.; Romero,~N.~A.; Sekino,~H.;
  Shelton,~W.~A.; Sundahl,~B.~E.; Thornton,~W.~S.; Valeev,~E.~F.;
  V{\'a}zquez-Mayagoitia,~{\'A}.; Vence,~N.; Yanai,~T.; Yokoi,~Y. MADNESS: A
  Multiresolution, Adaptive Numerical Environment for Scientific Simulation.
  \emph{SIAM J. Sci. Comput.} \textbf{2016}, \emph{38}, S123--S142\relax
\mciteBstWouldAddEndPuncttrue
\mciteSetBstMidEndSepPunct{\mcitedefaultmidpunct}
{\mcitedefaultendpunct}{\mcitedefaultseppunct}\relax
\EndOfBibitem
\bibitem[Kalos(1962)]{Kalos1962}
Kalos,~M.~H. Monte Carlo Calculations of the Ground State of Three- and
  Four-Body Nuclei. \emph{Phys. Rev.} \textbf{1962}, \emph{128},
  1791--1795\relax
\mciteBstWouldAddEndPuncttrue
\mciteSetBstMidEndSepPunct{\mcitedefaultmidpunct}
{\mcitedefaultendpunct}{\mcitedefaultseppunct}\relax
\EndOfBibitem
\bibitem[Bischoff(2014)]{Bischoff2014a}
Bischoff,~F.~A. Regularizing the molecular potential in electronic structure
  calculations. I. SCF methods. \emph{J. Chem. Phys.} \textbf{2014},
  \emph{141}, 184105\relax
\mciteBstWouldAddEndPuncttrue
\mciteSetBstMidEndSepPunct{\mcitedefaultmidpunct}
{\mcitedefaultendpunct}{\mcitedefaultseppunct}\relax
\EndOfBibitem
\bibitem[Bischoff(2014)]{Bischoff2014b}
Bischoff,~F.~A. Regularizing the molecular potential in electronic structure
  calculations. II. Many-body methods. \emph{J. Chem. Phys.} \textbf{2014},
  \emph{141}, 184106\relax
\mciteBstWouldAddEndPuncttrue
\mciteSetBstMidEndSepPunct{\mcitedefaultmidpunct}
{\mcitedefaultendpunct}{\mcitedefaultseppunct}\relax
\EndOfBibitem
\bibitem[Yanai \latin{et~al.}(2004)Yanai, Fann, Gan, Harrison, and
  Beylkin]{Yanai2004}
Yanai,~T.; Fann,~G.~I.; Gan,~Z.; Harrison,~R.~J.; Beylkin,~G. Multiresolution
  quantum chemistry in multiwavelet bases: Analytic derivatives for
  Hartree-Fock and density functional theory. \emph{J. Chem. Phys.}
  \textbf{2004}, \emph{121}, 2866--2876\relax
\mciteBstWouldAddEndPuncttrue
\mciteSetBstMidEndSepPunct{\mcitedefaultmidpunct}
{\mcitedefaultendpunct}{\mcitedefaultseppunct}\relax
\EndOfBibitem
\bibitem[Bischoff(2019)]{Bischoff2019}
  Bischoff,~F.~A. Computing accurate molecular properties in real space using
    multiresolution analysis. \emph{Adv. Quantum Chem.} \textbf{2019}, \emph{79},
    3--52\relax
  \mciteBstWouldAddEndPuncttrue
  \mciteSetBstMidEndSepPunct{\mcitedefaultmidpunct}
  {\mcitedefaultendpunct}{\mcitedefaultseppunct}\relax
\EndOfBibitem
\bibitem[Bischoff(2020)]{Bischoff2020}
Bischoff,~F.~A. Structure of the {H}$_3$ molecule in a strong homogeneous
  magnetic field as computed by the {H}artree-{F}ock method using
  multiresolution analysis. \emph{Phys. Rev. A} \textbf{2020}, \emph{101}, 053413\relax
\mciteBstWouldAddEndPuncttrue
\mciteSetBstMidEndSepPunct{\mcitedefaultmidpunct}
{\mcitedefaultendpunct}{\mcitedefaultseppunct}\relax
\EndOfBibitem
\bibitem[Sondheimer and Wilson(1951)Sondheimer, and Wilson]{Sondheimer1951}
Sondheimer,~E.~H.; Wilson,~A.~H. The diamagnetism of free electrons.
  \emph{Proc. R. Soc. London, Ser. A} \textbf{1951}, \emph{210}, 173--190\relax
\mciteBstWouldAddEndPuncttrue
\mciteSetBstMidEndSepPunct{\mcitedefaultmidpunct}
{\mcitedefaultendpunct}{\mcitedefaultseppunct}\relax
\EndOfBibitem
\bibitem[Beylkin and Monz{\'o}n(2005)Beylkin, and Monz{\'o}n]{Beylkin2005a}
Beylkin,~G.; Monz{\'o}n,~L. On approximation of functions by exponential sums.
  \emph{Appl. Comput. Harmon. Anal.} \textbf{2005}, \emph{19}, 17--48\relax
\mciteBstWouldAddEndPuncttrue
\mciteSetBstMidEndSepPunct{\mcitedefaultmidpunct}
{\mcitedefaultendpunct}{\mcitedefaultseppunct}\relax
\EndOfBibitem
\bibitem[Anderson \latin{et~al.}(2019)Anderson, Harrison, Sekino, Sundahl,
  Beylkin, Fann, Jensen, and Sagert]{bspline}
Anderson,~J.; Harrison,~R.~J.; Sekino,~H.; Sundahl,~B.; Beylkin,~G.;
  Fann,~G.~I.; Jensen,~S.~R.; Sagert,~I. On derivatives of smooth functions
  represented in multiwavelet bases. \emph{J. Comput. Phys.: X} \textbf{2019},
  \emph{4}, 100033\relax
\mciteBstWouldAddEndPuncttrue
\mciteSetBstMidEndSepPunct{\mcitedefaultmidpunct}
{\mcitedefaultendpunct}{\mcitedefaultseppunct}\relax
\EndOfBibitem
\bibitem[Ivanov and Schmelcher(2000)Ivanov, and Schmelcher]{Ivanov2000}
Ivanov,~M.~V.; Schmelcher,~P. Ground states of the atoms {H}, {He}, \ldots,
  {Ne} and their singly positive ions in strong magnetic fields: The high field
  regime. \emph{Phys. Rev. A} \textbf{2000}, \emph{61}, 022505\relax
\mciteBstWouldAddEndPuncttrue
\mciteSetBstMidEndSepPunct{\mcitedefaultmidpunct}
{\mcitedefaultendpunct}{\mcitedefaultseppunct}\relax
\EndOfBibitem
\bibitem[Jensen \latin{et~al.}(2017)Jensen, Saha, Flores-Livas, Huhn, Blum,
  Goedecker, and Frediani]{Jensen2017}
Jensen,~S.~R.; Saha,~S.; Flores-Livas,~J.~A.; Huhn,~W.; Blum,~V.;
  Goedecker,~S.; Frediani,~L. The Elephant in the Room of Density Functional
  Theory Calculations. \emph{J. Phys. Chem. Lett.} \textbf{2017}, \emph{8},
  1449--1457\relax
\mciteBstWouldAddEndPuncttrue
\mciteSetBstMidEndSepPunct{\mcitedefaultmidpunct}
{\mcitedefaultendpunct}{\mcitedefaultseppunct}\relax
\EndOfBibitem
\bibitem[Jensen \latin{et~al.}(2023)Jensen, Durdek, Bj{\o}rgve, Wind, Fl{\aa},
  and Frediani]{Jensen2023}
Jensen,~S.~R.; Durdek,~A.; Bj{\o}rgve,~M.; Wind,~P.; Fl{\aa},~T.; Frediani,~L.
  Kinetic energy-free {Hartree--Fock} equations: an integral formulation.
  \emph{J. Math. Chem.} \textbf{2023}, \emph{61}, 343--361\relax
\mciteBstWouldAddEndPuncttrue
\mciteSetBstMidEndSepPunct{\mcitedefaultmidpunct}
{\mcitedefaultendpunct}{\mcitedefaultseppunct}\relax
\EndOfBibitem
\end{mcitethebibliography}
\end{document}